\documentclass[twoside, twocolumn]{aastex631}

\usepackage{comment}

\usepackage{amsmath}

\RequirePackage{threeparttable}
\RequirePackage{booktabs}
\RequirePackage{multirow}
\usepackage{tabularx}
\newcolumntype{C}{>{\centering\arraybackslash}X}
\newcolumntype{L}{>{\raggedright\arraybackslash}X}

\usepackage{float}

\begin{document}

\title{High-Energy Neutrino Signatures of Cosmic-Ray Transport in Galaxy Clusters}

\author[0000-0002-6374-9321]{S. Adduci Faria}
\affiliation{Instituto de Astronomia, Geofísica e Ciências Atmosféricas, Universidade de São Paulo, \\
Cidade Universitária, R. do Matão, 1226, CEP 05508-090, São Paulo, SP, Brazil}

\author[0000-0003-2656-064X]{R. Alves Batista}
\affiliation{Universidade de São Paulo, Instituto de Física de São Carlos;\\ Av. Trabalhador São-carlense, 400. São~Carlos-SP, Brazil}
\affiliation{Sorbonne Université, Institut d'Astrophysique de Paris;\\
CNRS UMR 7095, 98 bis bd Arago 75014, Paris, France}


\author[0000-0001-8058-4752]{E. M. de Gouveia Dal Pino}
\affiliation{Instituto de Astronomia, Geofísica e Ciências Atmosféricas, Universidade de São Paulo, \\
Cidade Universitária, R. do Matão, 1226, CEP 05508-090, São Paulo, SP, Brazil}

\begin{abstract}
Galaxy clusters stand out as natural laboratories for studying the acceleration and propagation of high-energy cosmic rays. 
These environments host large-scale shocks and turbulence capable of accelerating cosmic rays to very high energies, while their size and magnetic fields can confine these particles for long periods. This confinement allows cosmic rays to interact with the intracluster gas and produce high-energy neutrinos and gamma rays.
In this work, we numerically investigate the diffusive transport of cosmic rays in galaxy clusters with different dynamical states and compare two spatial distributions of sources: a central source and sources distributed in proportion to the baryon density of the intracluster medium. We find that, for the same total injected cosmic-ray luminosity, the central-source configuration produces a differential neutrino flux approximately four times that of the extended-source configuration within the same environment.
The projected intensity maps and angular distributions of the flux further show that configurations with comparable production levels can nevertheless exhibit distinct spatial distributions. Among the systems with extended sources, the neutrino flux is higher in the relaxed cluster, while the spectra have similar shapes in all three environments. The merging and post-merger systems produce comparable fluxes but differ in the spatial and angular distributions of the emission.
Our results show that neutrino production depends not only on the power injected into cosmic rays, but also on where within the cluster these particles are injected and on the properties of the gas they traverse during transport.
\end{abstract}


\section{Introduction}
\label{sec:introduction}

Galaxy clusters are the largest gravitationally bound systems in the Universe. In these systems, most of the baryonic matter resides not in the galaxies themselves but in the intracluster medium (ICM), a hot, diffuse, and magnetized plasma that extends across megaparsec scales. The ICM typically reaches temperatures of $T\sim10^7$--$10^8\,\mathrm{K}$, with electron densities declining from $n_e\sim10^{-2}\,\mathrm{cm^{-3}}$ in the central regions to $n_e\lesssim10^{-4}\,\mathrm{cm^{-3}}$ in the outskirts \citep{sarazin1986x,vikhlinin2006chandra,croston2008,bohringer2010,walker2019physics}. Yet the ICM is not composed solely of thermal gas, as observations of diffuse radio emission confirm the presence of relativistic particles, while Faraday rotation measurements show that the plasma is permeated by magnetic fields of a few $\mu\mathrm{G}$ at cluster centers, with their strength decreasing toward the outskirts \citep{feretti2012clusters,brunetti2014cosmic,carilli2002cluster,bonafede2010galaxy}. The spatial structure of these fields also reflects the dynamical history of the clusters, as the accretion of matter and mergers drive turbulence and reorganize the magnetic field throughout their evolution \citep{vazza2018resolved,dominguez2019dynamical}.

In this setting, the vast extent of the ICM and the presence of magnetic fields allow galaxy clusters both to confine these particles and to accelerate them to high energies. Sources associated with cluster galaxies, such as active galactic nuclei (AGNs), can inject cosmic rays (CRs) into the intracluster medium, and, as these particles spread throughout the plasma, large-scale shocks and turbulence generated during structure formation can accelerate or reaccelerate them to extreme energies \citep{brunetti2014cosmic,Murase2008,FangMurase2018}. The way cosmic rays propagate through the ICM depends on their rigidity and on how efficiently the local magnetic field scatters and confines them. This efficiency is shaped by the strength and geometry of the field and by the characteristic scale of the turbulence \citep{bonafede2010galaxy,govoni2017sardinia,reichherzer2022regimes}. Thus, while lower-rigidity particles can remain confined for times far exceeding the ballistic crossing time of the cluster, higher-rigidity particles tend to escape more quickly because magnetic scattering becomes less efficient as rigidity increases \citep{FangOlinto2016,hussain2021high,hussainetal2023,condorelli2023clusters, hussain_2024}. The probability that a cosmic ray will collide with the ICM gas therefore depends not only on its energy, but also on where it is injected and on the regions of the plasma it traverses during transport.

In this work, we focus our analysis on the neutrinos produced through hadronic interactions of cosmic rays. When protons collide inelastically with 
the thermal gas in the ICM, these $pp$ interactions may produce neutral and charged pions, whose decays give rise to gamma rays, secondary leptons, and neutrinos \citep{kelner2006energy,kachelriess2019aafrag}. These interactions, however, are infrequent in the ICM. For a typical density of $n_{\rm H}\sim10^{-3}\,\mathrm{cm^{-3}}$, the characteristic energy-loss timescale for $pp$ interactions around $1 \, \mathrm{PeV}$ is $t_{pp}\sim40\,\mathrm{Gyr}$. This timescale varies only moderately across the TeV--PeV range and scales inversely with the gas density, $t_{pp}\propto n_{\rm H}^{-1}$ \citep{berezinsky1997,murase2013galaxy,hussain2021high}. Since this timescale is far longer than the age of the Universe, protons must remain confined for long periods or repeatedly traverse the denser central regions of the plasma for these interactions to produce significant neutrino emission. Neutrino production therefore depends on both the spatial and spectral distributions of the protons and the density of the gas they encounter along their trajectories. Even for the same cosmic-ray injection rate, clusters with different dynamical states and gas distributions can thus produce distinct neutrino signals \citep{pinzke2010simulating,FangOlinto2016,FangMurase2018, hussain2021high, hussainetal2023, hussain_2024}.

Mergers and the accretion of matter along filaments break the symmetry of galaxy clusters, generating substructures and asymmetries as well as inhomogeneities in the gas distribution, commonly referred to as clumping, while also reshaping the turbulence and magnetic field \citep{eckert2013,vazza2013clumping,walker2019physics,vazza2018resolved}. All of these perturbations directly alter both the distribution of cosmic rays and the density of the medium they traverse. Although one-dimensional and one-zone models remain useful for estimating the average integrated emission, they do not retain these local variations or reproduce the asymmetric morphology of the emission.
Moreover, the spatial distribution of the sources also influences neutrino production because it determines the local environment into which cosmic rays are injected and the regions of the ICM that they subsequently traverse. Previous studies have shown that source populations concentrated toward the central regions tend to favor hadronic interactions, whereas particles injected farther out escape more readily \citep{murase2013galaxy,FangOlinto2016,hussain2021high}. Even within the same cluster, a central source and a source population that traces the baryonic matter distribution can therefore yield neutrino emission with distinct intensities and spatial distributions.

Radio and gamma-ray observations provide complementary information on these scenarios. Diffuse radio emission confirms the presence of relativistic leptons, primarily electrons and positrons, spiraling around the magnetic field lines of the ICM. It does not, however,  directly constrain the population of cosmic-ray protons responsible for the hadronic production of neutrinos and gamma rays considered here.
By contrast, searches for diffuse gamma-ray emission can constrain this hadronic content, although the resulting limits depend on the assumptions adopted for the spatial distribution and spectrum of the CR population \citep{ackermann2014clusters,ackermann2016coma}. In the case of the Coma cluster, evidence for a possible gamma-ray component has been reported in several analyses of \textit{Fermi}-LAT data \citep{xi2018coma, adam2021coma, baghmanyan2022coma}, although the origin and morphology of this emission remain uncertain. A compact point source can account for much of the observed emission, although extended-emission models provide a better description of the data, and the interpretation remains sensitive to uncertainties in the spatial and spectral modeling \citep{adam2021coma}. More recently, at TeV energies, LHAASO analyzed the Coma, Perseus, and Virgo clusters but found no significant diffuse emission and placed upper limits on their gamma-ray fluxes \citep{cao2025lhaaso}.

It is precisely in this context that neutrinos provide an ideal probe, as they offer a direct signature of hadronic interactions in the ICM. Because they carry no electric charge, neutrinos are not deflected by magnetic fields. Their weak interaction with matter allows them to travel across cosmological distances without significant attenuation. From an observational standpoint, IceCube first detected a diffuse flux of astrophysical neutrinos at energies ranging from tens of TeV to a few PeV \citep{icecube2013evidence,Aartsen2014}. Subsequent studies characterized this flux with greater precision \citep{Aartsen2017,Aartsen2020}, although its dominant sources have yet to be identified. Nevertheless, stacking analyses combining the expected signals from multiple clusters have found no statistically significant evidence of emission associated with this population and, in the most restrictive scenario considered, constrained the contribution of these systems to only $4.6\%$ of the diffuse neutrino flux \citep{Abbasi2022}. Even so, the absence of a detection does not mean that galaxy clusters do not contribute to this flux, nor does it directly establish a maximum value for the power injected into cosmic rays, because the conversion of this power into an observable flux also depends on how the protons are distributed during transport and on the density of the gas they encounter along their trajectories \citep{FangOlinto2016,FangMurase2018,hussain2021high,hussainetal2023}.

In light of these questions, the central goal of this work is to obtain spatially resolved predictions for high-energy neutrino emission from individual galaxy clusters and thereby understand how the three-dimensional structure of the ICM and the location of the sources affect the conversion of the power injected into CRs into an observable neutrino signal. To this end, we employ MHD simulations of three environments representing different stages of cluster evolution: a relaxed system, a system undergoing a merger, and a post-merger system \citep{vazza2018resolved,dominguez2019dynamical}. Using these models, we investigate how the spatial distribution of the sources changes CR transport and neutrino emission, how the gas and magnetic-field structures in each environment modify the total neutrino production and spectral shape, and whether these differences also appear in the projected spatial distribution and anisotropy of the signal.


\section{Cluster Configurations}
\label{sec:cluster_config}

To model the intracluster medium, we use the three-dimensional distributions of baryonic matter density and magnetic field extracted from MHD simulations. We select three models representing distinct dynamical states: relaxed, merging, and post-merger. We denote the relaxed, merging, and post-merger systems as \textsc{REL}, \textsc{MER}, and \textsc{PMR}, respectively, corresponding to simulations E14, E5A, and E18B from the catalog of \citet{dominguez2019dynamical}. In addition to comparing these different environments, we consider two geometries for the location of the cosmic-ray sources: a central source (denoted by \textsc{C}) and an extended-source population that traces the baryonic matter (denoted by \textsc{D}). Using these two source distributions, we analyze four configurations: a central source in the relaxed system (\textsc{REL-C}) and sources that trace the baryonic matter in each of the three environments (\textsc{REL-D}, \textsc{MER-D}, and \textsc{PMR-D}).

\subsection{MHD Models}

The three-dimensional fields used in this work were extracted from the sample of galaxy clusters simulated by \citet{dominguez2019dynamical} with the adaptive mesh refinement code \textsc{Enzo} \citep{bryan2014enzo}. These simulations are cosmological, non-radiative, and based on ideal MHD, with a uniform comoving seed magnetic field of $0.1\,\mathrm{nG}$ introduced at $z=30$. Starting from this seed, the magnetic field was amplified throughout structure formation through both the gravitational compression of the gas and a small-scale dynamo driven by turbulent motions in the plasma \citep{vazza2018resolved,dominguez2019dynamical}.

By the final stage of the simulations, adaptive refinement allowed the entire virial volume to be resolved with cells of $15.8\,\mathrm{kpc}$ or smaller, while most of the region within $1\,\mathrm{Mpc}$ of the cluster center reached the maximum resolution of $3.95\,\mathrm{kpc}$. Despite this high spatial resolution, the simulations adopt a non-radiative treatment and therefore do not include gas cooling, star formation, or feedback mechanisms, so dissipation at the smallest scales is entirely numerical \citep{vazza2018resolved,dominguez2019dynamical}. Because the three environments have distinct global properties, assembly histories, and three-dimensional structures, we treat each of them as an individual case study. Their main global properties are summarized in Table~\ref{tab:cluster_models}.

\begin{table}[t]
\centering
\caption{Global properties of the MHD models and the nomenclature adopted in this work. The parameter $B_0$ denotes the mean magnetic-field strength in the central region ($r\leq200\,\mathrm{kpc}$).}
\label{tab:cluster_models}
\begin{tabular}{lccc}
\toprule
Model & $M_{100}$ [$10^{15}\,M_\odot$] &
$R_{100}$ [Mpc] &
$B_0$ [$\mu\mathrm{G}$] \\
\midrule
Relaxed (\textsc{REL}) & 1.00 & 2.60 & 1.726 \\
Merging (\textsc{MER}) & 0.66 & 2.18 & 1.050 \\
Post-merger (\textsc{PMR}) & 1.37 & 2.80 & 1.716 \\
\bottomrule
\end{tabular}
\end{table}

\subsection{Fields used in the transport}

To model CR transport in the \textsc{REL}, \textsc{MER}, and \textsc{PMR} environments, we adopt the lowest-redshift snapshot available, corresponding to $z_{\rm snap}=0.02$, and keep the gas and magnetic-field distributions fixed throughout the propagation. The input data for our calculations consist of the three-dimensional distribution of the baryonic mass density, $\rho_{\rm b}$, and the three Cartesian components of the magnetic field, $\boldsymbol{B}=(B_x,B_y,B_z)$. These data were made publicly available by F.~Vazza and collaborators\footnote{\url{https://cosmosimfrazza.eu/amr_clusters}} on uniform grids containing $1280^3$ cells, with a cell size of $3.95\,\mathrm{kpc}$ and a box side length of $5.056\,\mathrm{Mpc}$. By using these fields directly, we preserve all asymmetries and local variations in the plasma in our propagation calculations.

\begin{figure*}[t]
\centering
\includegraphics[width=\textwidth]{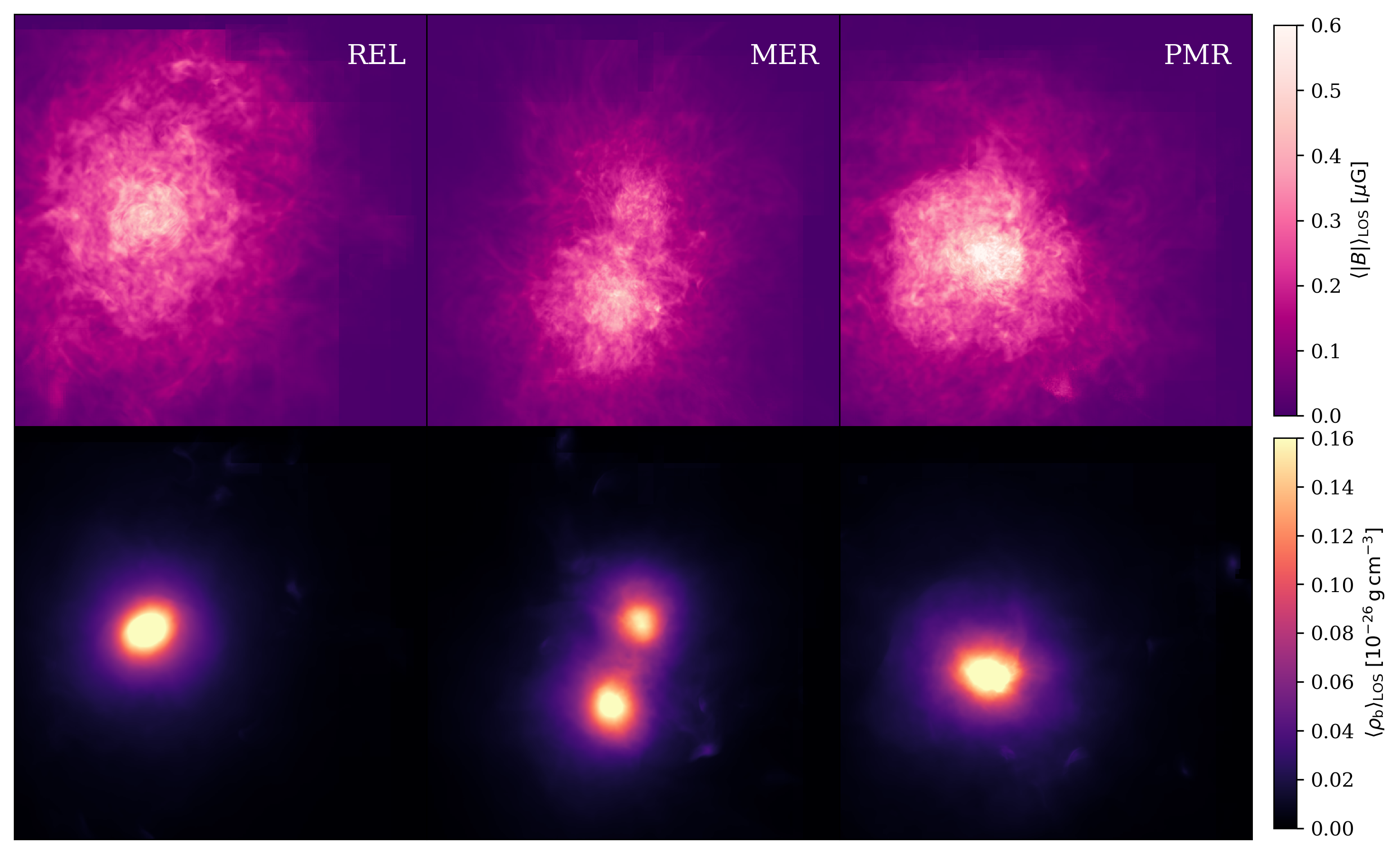}
\caption{Projected distributions of the magnetic-field strength, $\langle|\boldsymbol{B}|\rangle_{\mathrm{los}}$ (top panels), and baryonic mass density, $\langle\rho_{\rm b}\rangle_{\mathrm{los}}$ (bottom panels), obtained by averaging along the line of sight, taken to be the $z$ axis. From left to right, the columns show the relaxed (\textsc{REL}), merging (\textsc{MER}), and post-merger (\textsc{PMR}) environments. For each quantity, the same color scale is used across the three environments, allowing a direct comparison.}
\label{fig:maps_2D}
\end{figure*}

To compare the three environments on the same physical scale, we define an analysis sphere of radius $R=2\,\mathrm{Mpc}$ centered on each cluster. We choose this fixed scale instead of the characteristic radius $R_{100}$ because, for some of the models, part of the sphere defined by this radius would extend beyond the available numerical cube. Figure~\ref{fig:maps_2D} shows the projected distributions of these fields in the three environments.

\begin{figure}[t]
\centering
\includegraphics[width=\columnwidth]{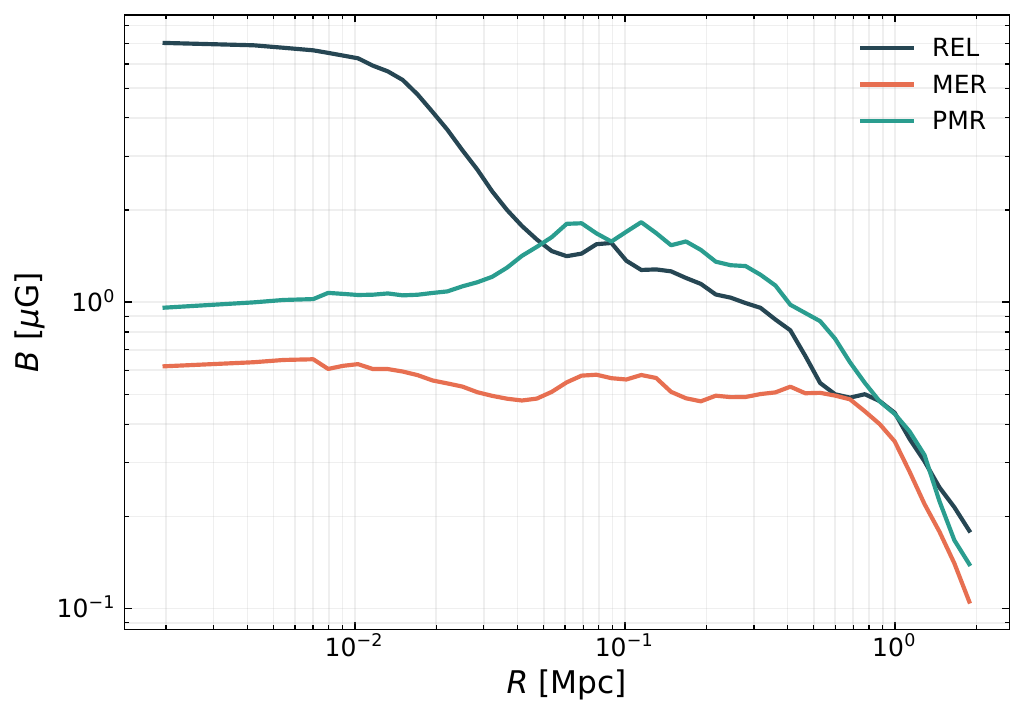}
\caption{Radial profiles of the magnetic-field strength for the relaxed (\textsc{REL}), merging (\textsc{MER}), and post-merger (\textsc{PMR}) environments. For each profile, the field strength is averaged over spherical shells centered on the cluster.}
\label{fig:radial_magnetic_field}
\end{figure}

We also compare how the volume-averaged magnetic-field strength varies with distance from the center of each cluster (Figure~\ref{fig:radial_magnetic_field}). The mean magnetic-field strength decreases toward the outskirts in all three environments, although its central value and radial profile differ from one cluster to another.

\section{Numerical Methods}
\label{sec:numerical_method}

We divide the numerical methodology into two stages. First, we use \texttt{CRPropa}~3 \citep{batista2016crpropa, batista2022crpropa} and its algorithm for diffusive propagation~\citep{merten2017crpropa} to simulate the diffusive propagation of high-energy protons through the three-dimensional structure of the ICM from the moment of injection. Using the particle states recorded at different effective propagation times, we reconstruct the spatial and energy distributions of the proton population in each environment. In the second stage, we use this reconstruction to calculate, in post-processing, the neutrino emissivity produced by inelastic proton--proton ($pp$) collisions.

\subsection{Source Injection and Normalization}
\label{sec:injection}

To model proton injection, we adopt two source geometries. In the distributed configurations (\textsc{REL-D}, \textsc{MER-D}, and \textsc{PMR-D}), the initial particle positions are drawn throughout the MHD volume with a probability proportional to the local baryonic density, $\rho_{\rm b}$. This prescription represents a continuous population of sources, without individually modeling galaxies or AGNs. By contrast, in the \textsc{REL-C} configuration, the entire proton population is injected at a single point located at the peak of the baryonic density in the relaxed environment, which we adopt as the cluster center. Although the positions are drawn throughout the entire MHD cube, all extended sources in the Monte Carlo realizations analyzed here lie within $R=2\,\mathrm{Mpc}$.

In all configurations, we inject only protons with initial energies between $E^{\mathrm{sim}}_{\min}=10\,\mathrm{GeV}$ and $E_{\max}^{\rm sim}=100\,\mathrm{EeV}$. To maintain good statistics across this entire range, especially at the highest energies, we draw the initial energies according to $g(E)\propto E^{-1}$, which yields a uniform number of particles per energy decade. We then assign statistical weights to the particles to reproduce, in post-processing, the physical injection spectrum
\begin{equation}
Q_p(E)\propto E^{-\alpha}\exp\left(-\frac{E}{E_{\rm cut}}\right),
\end{equation}
where $\alpha$ is the spectral index and $E_{\rm cut}$ is the cutoff energy.

We normalize the spectrum $Q_p(E)$ by requiring the total luminosity injected into cosmic rays to satisfy
\begin{equation}
L_{\rm CR} \equiv \int_{E^{\mathrm{sim}}_{\min}}^{E_{\max}^{\rm sim}} E\,Q_p(E)\,{\rm d}E = \eta_{\rm CR}L_X.
\end{equation}
We adopt $\eta_{\rm CR}=0.02$, corresponding to the $2\%$ fraction considered by \citet{hussain2021high}. As a reference, we use the X-ray luminosity of the Coma cluster in the $0.1\text{--}2.4\,\mathrm{keV}$ band reported by \citet{reiprich2002mass}, which, after rescaling to $H_0=70\,\mathrm{km\,s^{-1}\,Mpc^{-1}}$, corresponds to $L_X=4.04\times10^{44}\,\mathrm{erg\,s^{-1}}$, giving 
$L_{\rm CR}=8.08\times10^{42}\,\mathrm{erg\,s^{-1}}$.
We adopt this same value of $L_{\rm CR}$ in all four configurations. The Coma luminosity and the value of $\eta_{\rm CR}$ serve only as references for setting this normalization and are not used to characterize the simulated clusters.

\subsection{Transport and Propagation Conditions}

We model the diffusive transport of protons using the stochastic differential equation module in \texttt{CRPropa}, with the Euler--Maruyama integration scheme \citep{merten2017crpropa}. To describe anisotropic diffusion in the plasma, the local direction of the magnetic field $\boldsymbol{B}$ sets the orientation of the diffusion tensor at each point. The diffusion coefficients parallel and perpendicular to the magnetic-field lines are given by
\begin{equation}
\kappa_{\parallel}(E) = \kappa_0 \left(\frac{E}{4\,\mathrm{GeV}}\right)^{1/3}, \qquad \kappa_{\perp} = 0.1\,\kappa_{\parallel},
\label{eq:diffusion_coefficients}
\end{equation}
where we adopt the normalization $\kappa_0 = 6.1 \times 10^{24}\,\mathrm{m^2\,s^{-1}}$. The $E^{1/3}$ dependence corresponds to the Kolmogorov turbulence regime and, for the ultrarelativistic protons considered here, also describes how transport scales with particle rigidity.

We adopt the same scalar prescription for the diffusion coefficients in all four configurations. The coefficients depend on the particle rigidity and on the fixed ratio between the parallel and perpendicular components, but do not include an explicit dependence on the local magnetic-field strength $|\boldsymbol B|$. The magnetic field enters the transport calculation through the local orientation of the anisotropic diffusion tensor. In this treatment, the MHD fields provide the local direction and three-dimensional structure of the transport, while $\kappa_{\parallel}$ and $\kappa_{\perp}$ describe the scattering associated with unresolved magnetic fluctuations. To control the integration step, we adopt a tolerance of $10^{-3}$, with $c\Delta t_{\min}=1\,\mathrm{kpc}$ and  $c\Delta t_{\max}=10\,\mathrm{Mpc}$. 

During propagation, we model the spatial transport of cosmic rays exclusively through anisotropic diffusion in static MHD fields. We therefore do not include advection by the gas flow, cosmic-ray streaming, or adiabatic energy gains and losses. This choice allows us to isolate the effects of diffusion and of the three-dimensional magnetic-field structure, although the absence of these processes remains a limitation of the model, particularly for the longest propagation times and lowest energies considered.

During this same stage, we include hadronic $pp$ interactions through an adaptation of the implementation presented by \citet{dorner2025uncertainties}, using the \textsc{AAFrag} interaction tables \citep{kachelriess2019aafrag,koldobskiy2021secondaries},
as well as photopion production and Bethe--Heitler pair production on the cosmic microwave background and the extragalactic background light modeled by \citet{Saldana2021}. These processes modify the proton population during transport, but the neutrino emissivity used in our analysis is calculated later, in post-processing, from the reconstructed population and the \textsc{AAFrag} tables. We therefore do not use the neutrinos produced directly during propagation, nor do we track the other secondary particles or the development of electromagnetic cascades.

We follow the propagation of each proton until it crosses one of the faces of the cube, its energy falls below $10\,\mathrm{GeV}$, or its accumulated propagation length reaches the limit $\ell_k$ defined for each run. The largest limit considered is $\ell_{\max}=3000\,\mathrm{Mpc}$, corresponding to an effective propagation time of $t_{\max}=\ell_{\max}/c\simeq9.8\,\mathrm{Gyr}$.

\subsection{Reconstruction of the Proton Population}

To follow the temporal evolution of the proton population in the ICM, we use eight sets of particle states for each configuration, recorded at the accumulated propagation lengths $\ell_k\in\{1,3,10,30,100,300,1000,3000\}\,\mathrm{Mpc}$, to which we associate the effective times $t_k=\ell_k/c$. We keep the same physical conditions and transport parameters at all times and process the states recorded at each $t_k$ separately. At the end of each propagation run, we accumulate in the histogram $H_k$ the positions and energies of the protons that remain within the domain, without including intermediate states along their trajectories.

For each propagation time $t_k$, we use the positions, energies, and statistical weights of the protons that remain within the analysis sphere, $r\leq R=2\,\mathrm{Mpc}$, to construct the histogram $H_k(E_m,\mathbf{x}_i)$. The proton states are distributed over a uniform grid of $32^3$ voxels covering a cube of side length $4\,\mathrm{Mpc}$ centered on the cluster.

To reconstruct the population produced by continuous injection at a constant rate, we combine the histograms obtained at the eight propagation times,
\begin{equation}
H_{{\rm eff},mi} = \sum_{k=1}^{N} \omega_k^{(t)} H_k(E_m,\mathbf{x}_i) \simeq \int_{t_{\min}}^{t_{\max}} H(E_m,\mathbf{x}_i,t)\, \mathrm{d}t,
\label{eq:continuous_population}
\end{equation}
where $N=8$, $t_{\min}\simeq3.3\,\mathrm{Myr}$, and $t_{\max}\simeq9.8\,\mathrm{Gyr}$. The temporal weights $\omega_k^{(t)}$ account for the unequal spacing between the recorded states and are given in Appendix~\ref{app:proton_population_reconstruction}. 
Here, $t_{\max}$ is the longest proton propagation time included in the reconstruction and is the same for all four configurations. For each cluster, we use the gas and magnetic-field distributions from the snapshot at $z_{\rm snap}=0.02$ and keep them fixed throughout the propagation. For protons that propagate for several Gyr, this approximation does not account for changes in the cluster environment since injection. In the relaxed cluster, we compare neutrino production for central and extended injection. We then compare the three environments using the same extended-source prescription, in which the sources trace the baryonic matter density of each cluster.

The reconstructed proton number density is given by
\begin{equation}
n_{p,mi}
=
\frac{
A_{\rm src}H_{{\rm eff},mi}
}{
\Delta E_m\,\Delta V_i
},
\label{eq:proton_density_reconstruction}
\end{equation}
where $A_{\rm src}$ is determined from the luminosity $L_{\rm CR}$ adopted in Subsection~\ref{sec:injection}, while $\Delta E_m$ and $\Delta V_i$ are the energy-bin width and voxel volume, respectively. The quantity $n_p(E,\mathbf{x})$ represents the mean number of protons per unit volume and energy in each voxel and is expressed in $\mathrm{cm^{-3}\,eV^{-1}}$.

\subsection{Neutrino Production and Observables}

Before accounting for flavor oscillations, we use $q_{\nu}$ to represent the sum of the $\nu_e$, $\bar{\nu}_e$, $\nu_\mu$, and $\bar{\nu}_\mu$ components provided by \textsc{AAFrag} \citep{kachelriess2019aafrag,koldobskiy2021secondaries}. 
We assume an isotropic angular distribution for the high-energy proton population and calculate the differential neutrino emissivity as
\begin{equation}
\begin{aligned}
q_{\nu}(E_\nu,\mathbf{x})
&=
c\,n_{\rm H}(\mathbf{x})
\int n_p(E_p,\mathbf{x}) \\
&\quad\times
\frac{\mathrm{d}\sigma_{pp\rightarrow\nu}}
{\mathrm{d}E_\nu}(E_p,E_\nu)\,
\mathrm{d}E_p.
\end{aligned}
\label{eq:neutrino_emissivity}
\end{equation}
This emissivity is integrated over all directions and expressed in units of $\mathrm{cm^{-3}\,s^{-1}\,eV^{-1}}$. For the ICM gas, we adopt  $n_{\rm H}=0.76\,\rho_{\rm b}/m_p$ for the  number density of the targets, and neglect interactions with helium and heavier nuclei.

In each voxel, we evaluate $q_{\nu}$ using the mean proton density $n_p(E_p,\mathbf{x})$ and the value of $n_{\rm H}$ at the center of the cell, without accounting for variations within the voxel. We then integrate this emissivity over the volume of the analysis sphere of radius $R=2\,\mathrm{Mpc}$ to obtain the differential production spectrum
\begin{equation}
\frac{\mathrm{d}\dot{N}_{\nu}}
{\mathrm{d}E_\nu}(E_\nu;R)
=
\int_{|\mathbf{x}|\leq R}
q_{\nu}(E_\nu,\mathbf{x})\,
\mathrm{d}V.
\label{eq:integrated_neutrino_production}
\end{equation}
This spectrum is defined in the cluster rest frame and expressed in units of $\mathrm{s^{-1}\,eV^{-1}}$.

Vacuum flavor oscillations redistribute this production among $\nu_e$, $\nu_\mu$, and $\nu_\tau$ without changing the total number of neutrinos and antineutrinos. For a cluster at redshift $z_{\rm obs}$, the total differential flux expected at Earth is given by
\begin{equation}
\begin{aligned}
\phi_{\nu}^{\rm Earth}(E_{\nu,\rm obs})
&=
\frac{(1+z_{\rm obs})^2}{4\pi d_L^2} \\
&\quad\times
\frac{\mathrm{d}\dot{N}_{\nu}}{\mathrm{d}E_\nu}
\left[(1+z_{\rm obs})E_{\nu,\rm obs};R\right].
\end{aligned}
\label{eq:earth_neutrino_flux}
\end{equation}
For the differential number flux, the factors associated with time dilation and the transformation of the energy interval cancel. Thus, when we express the flux in terms of the luminosity distance, we obtain the factor $(1+z_{\rm obs})^2$. The flux $\phi_{\nu}^{\rm Earth}$ is expressed in units of $\mathrm{cm^{-2}\,s^{-1}\,eV^{-1}}$.

To compare the four configurations under the same observational conditions, we place all systems at the redshift of Coma, $z_{\rm obs}=0.0234$. Adopting $d_L=(c/H_0)z_{\rm obs}(1+z_{\rm obs})$, with $H_0=70\,\mathrm{km\,s^{-1}\,Mpc^{-1}}$, we obtain $d_L=102.6\,\mathrm{Mpc}$. These values are used only in the transformation to the observer frame.

\subsection{Emission Maps and Angular Distribution of the Neutrino Flux}
\label{sec:methods_neutrino_maps}

To examine how neutrino emission is distributed throughout the ICM, we construct projected-intensity maps in the $xy$ plane for two energy bands: $10^{14}$--$10^{16}\,\mathrm{eV}$ and $10^{16}$--$10^{17}\,\mathrm{eV}$. In all cases, we include only the emission produced within $R=2\,\mathrm{Mpc}$. The definition of the projected intensity and the details of this calculation are presented in Appendix~\ref{app:projected_intensity}.

In addition to the projected intensity, we analyze the angular distribution of the normal component of the neutrino flux across a sphere of radius $R_{\rm surf}\simeq2\,\mathrm{Mpc}$. This distribution allows us to determine whether the flux crosses the surface approximately uniformly or whether the emission is concentrated along particular directions. Because this sphere is an internal surface within the computational domain, the maps describe how the flux leaves the region analyzed and do not represent the arrival directions of neutrinos at Earth.

We discretize the surface using \texttt{HEALPix} \citep{healpix2005}, adopting $N_{\rm side}=64$, and perform the angular integration using $N_{\rm LOS}=1000$ directions per pixel. We repeat the calculation with $N_{\rm side}=128$ as a numerical convergence test. The details of this calculation and the definitions of $F_p$, the contrast $\delta_F$, and the dipole amplitude $A_{\rm dip}$ are presented in Appendix~\ref{app:surface_flux}. To facilitate the visualization of differences among the configurations, the contrast maps are smoothed with a Gaussian filter of $\mathrm{FWHM}=3^\circ$. The values of $A_{\rm dip}$ are calculated from the original maps before this filter is applied.


\section{Results}
\label{sec:results}

\subsection{Neutrino Production and Expected Flux at Earth}
\label{sec:results_spectra_cluster_earth}

\begin{figure}[t]
\centering
\includegraphics[width=\columnwidth]{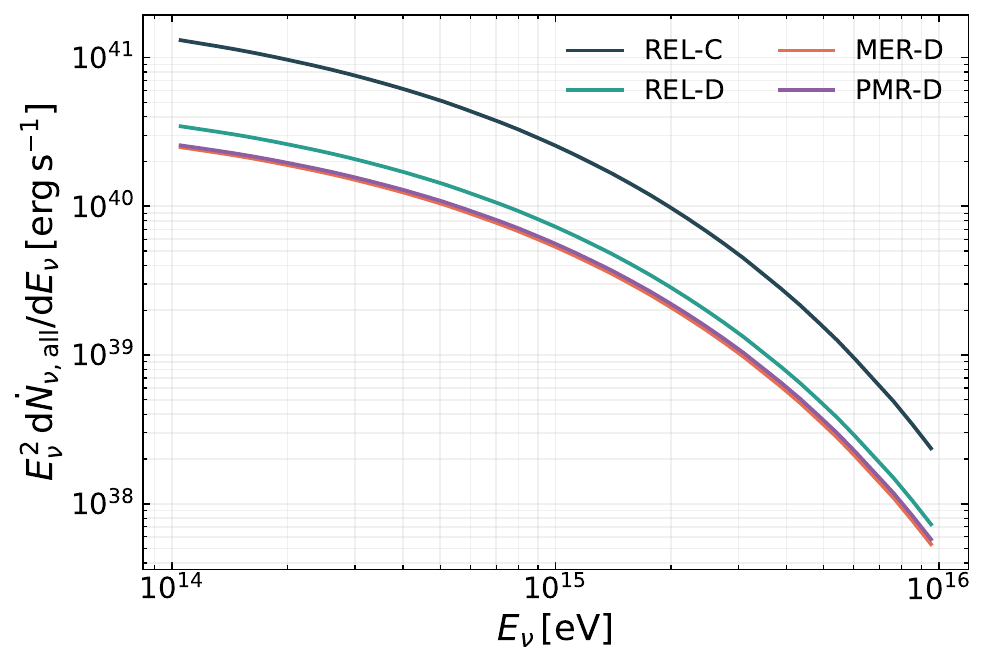}
\caption{Neutrino and antineutrino production spectra for \textsc{REL-C}, \textsc{REL-D}, \textsc{MER-D}, and \textsc{PMR-D}, shown as $E_\nu^2\,\mathrm{d}\dot{N}_{\nu}/\mathrm{d}E_\nu$. The emissivity is integrated over the volume enclosed within $R=2\,\mathrm{Mpc}$. The results are presented in the cluster rest frame, assuming $\alpha=2.0$, $E_{\rm cut}=10^{16}\,\mathrm{eV}$, and the same luminosity $L_{\rm CR}$ in all four configurations.}
\label{fig:production_spectra}
\end{figure}

In Figure~\ref{fig:production_spectra}, we compare the neutrino and antineutrino production spectra of the four configurations in the cluster rest frame.

The \textsc{REL-C} configuration produces more neutrinos across the entire energy range analyzed. Among the extended-source configurations, \textsc{REL-D} has the highest production, while \textsc{MER-D} and \textsc{PMR-D} remain close, with \textsc{PMR-D} slightly above \textsc{MER-D}. Although their amplitudes differ, the four spectra have similar shapes. The dependence of these results on $\alpha$ and $E_{\rm cut}$ is presented in Appendix~\ref{app:injection_parameter_dependence}.

\begin{figure}[t]
\centering
\includegraphics[width=\columnwidth]{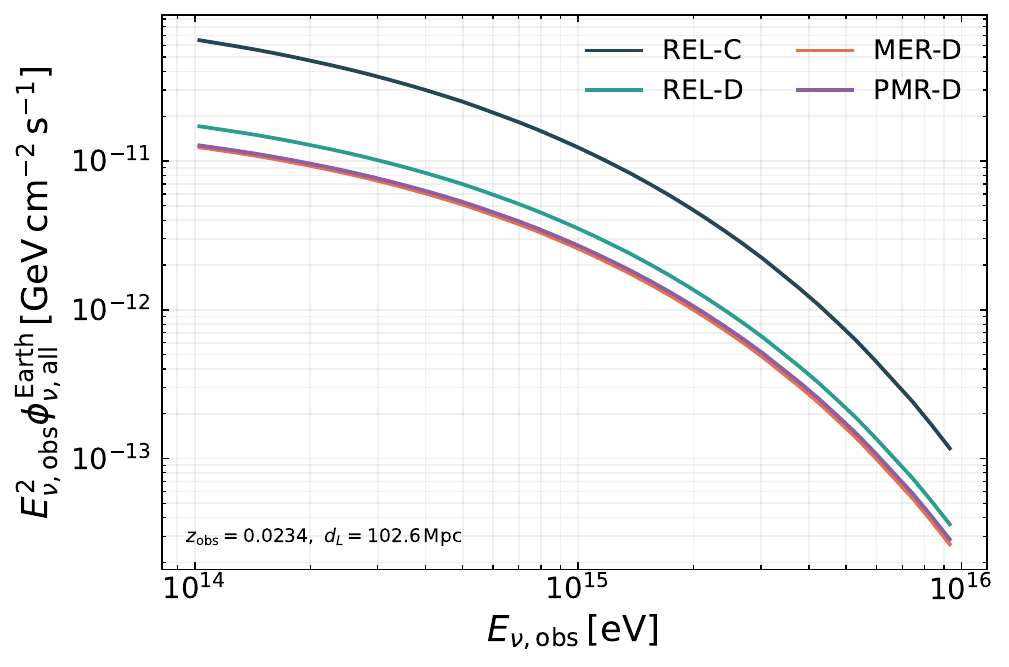}
\caption{Differential neutrino and antineutrino fluxes expected at Earth for \textsc{REL-C}, \textsc{REL-D}, \textsc{MER-D}, and \textsc{PMR-D}, expressed as $E_{\nu,\rm obs}^2\phi_{\nu}^{\rm Earth}$. We adopt the redshift of Coma, $z_{\rm obs}=0.0234$, for all four configurations. The fluxes correspond to the emission produced within $R=2\,\mathrm{Mpc}$, assuming $\alpha=2.0$ and $E_{\rm cut}=10^{16}\,\mathrm{eV}$.}
\label{fig:earth_neutrino_flux}
\end{figure}

Using the redshift and luminosity distance of Coma as a common observational reference, we obtain the expected fluxes at Earth shown in Figure~\ref{fig:earth_neutrino_flux}.

Because the same values of $z_{\rm obs}$ and $d_L$ are used for all four configurations, the transformation to the observer frame does not alter the relative differences among them. Table~\ref{tab:main_results} summarizes the spectral values of the four configurations at $1$ and $10\,\mathrm{PeV}$ for the fiducial case.

\begin{table*}[t]
\centering
\caption{Summary of the spectral values of the four configurations at $1$ and $10\,\mathrm{PeV}$. The results correspond to the fiducial case, with $\alpha=2.0$, $E_{\rm cut}=10^{16}\,\mathrm{eV}$, and $L_{\rm CR}=8.079\times10^{42}\,\mathrm{erg\,s^{-1}}$.}
\label{tab:main_results}
\begin{tabular}{lcccc}
\toprule
& \multicolumn{2}{c}{$E_\nu^2\,\mathrm{d}\dot{N}_\nu/\mathrm{d}E_\nu$ [erg s$^{-1}$]} & \multicolumn{2}{c}{$E_\nu^2\phi_\nu^{\rm Earth}$ [GeV cm$^{-2}$ s$^{-1}$]} \\
\cmidrule(lr){2-3}\cmidrule(lr){4-5}
Configuration & $1\,\mathrm{PeV}$ & $10\,\mathrm{PeV}$ & $1\,\mathrm{PeV}$ & $10\,\mathrm{PeV}$ \\
\midrule
\textsc{REL-C} & $2.558\times10^{40}$ & $2.015\times10^{38}$ & $1.234\times10^{-11}$ & $9.254\times10^{-14}$ \\
\textsc{REL-D} & $7.283\times10^{39}$ & $6.229\times10^{37}$ & $3.515\times10^{-12}$ & $2.863\times10^{-14}$ \\
\textsc{MER-D} & $5.340\times10^{39}$ & $4.575\times10^{37}$ & $2.577\times10^{-12}$ & $2.103\times10^{-14}$ \\
\textsc{PMR-D} & $5.597\times10^{39}$ & $4.940\times10^{37}$ & $2.702\times10^{-12}$ & $2.271\times10^{-14}$ \\
\bottomrule
\end{tabular}
\end{table*}

\subsection{Effect of the Spatial Distribution of Sources}
\label{sec:results_injection_geometry}

To evaluate the effect of the spatial distribution of the sources, we compare \textsc{REL-C} and \textsc{REL-D} while keeping all other simulation conditions fixed. We define the ratio between the fluxes expected at Earth as
\begin{equation}
\mathcal{R}_{\rm geom}^{\rm Earth}(E_{\nu,\rm obs})
=
\frac{
\phi_{\nu}^{\rm Earth,REL-D}(E_{\nu,\rm obs})
}{
\phi_{\nu}^{\rm Earth,REL-C}(E_{\nu,\rm obs})
}.
\label{eq:geometry_ratio}
\end{equation}

\begin{figure}[t]
\centering
\includegraphics[width=\columnwidth]{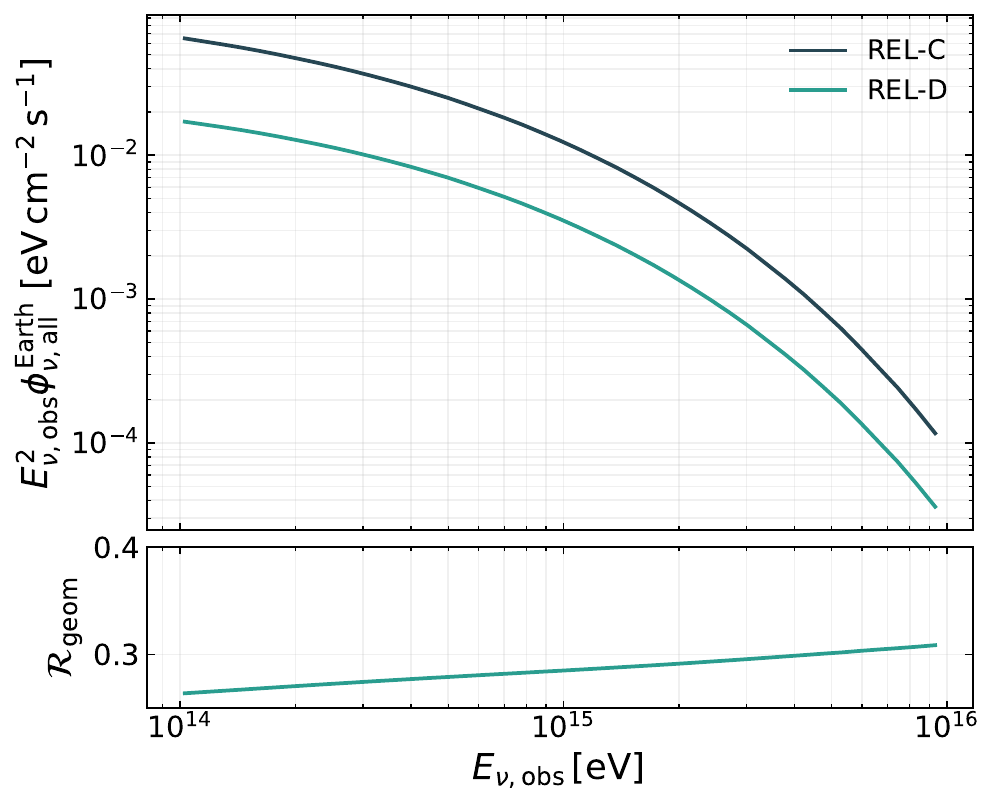}
\caption{Differential neutrino and antineutrino fluxes expected at Earth for \textsc{REL-C} and \textsc{REL-D} (top panel), and the ratio $\mathcal{R}_{\rm geom}^{\rm Earth}$ between the two configurations (bottom panel). The results correspond to the emission produced within $R=2\,\mathrm{Mpc}$, assuming $\alpha=2.0$ and $E_{\rm cut}=10^{16}\,\mathrm{eV}$.}
\label{fig:geometry_ratio}
\end{figure}

Figure~\ref{fig:geometry_ratio} shows the fluxes of the two configurations and the ratio $\mathcal{R}_{\rm geom}^{\rm Earth}$.

The ratio $\mathcal{R}_{\rm geom}^{\rm Earth}$ remains between $0.26$ and $0.30$ across the entire energy range analyzed and increases slightly with energy. Thus, even for the same total cosmic-ray luminosity, the central-source configuration produces between $3.3$ and $3.8$ times as many neutrinos as the extended-source configuration. The values at selected energies are listed in Table~\ref{tab:energy_dependent_flux_ratios}.

\subsection{Comparison of the MHD Environments}
\label{sec:results_mhd_comparison}

To compare the three environments with extended sources, we adopt \textsc{REL-D} as the reference and define
\begin{equation}
\mathcal{R}_{\rm MHD}^{\rm Earth,(i)}(E_{\nu,\rm obs})
=
\frac{
\phi_{\nu}^{\rm Earth,(i)}(E_{\nu,\rm obs})
}{
\phi_{\nu}^{\rm Earth,REL-D}(E_{\nu,\rm obs})
},
\label{eq:mhd_environment_ratio}
\end{equation}
with $i\in\{\mathrm{MER\text{-}D},\,\mathrm{PMR\text{-}D}\}$. Across all three configurations, we keep $L_{\rm CR}$, the injection spectrum, and the transport parameters fixed, and adopt the same source prescription, $S(\mathbf{x})\propto\rho_{\rm b}(\mathbf{x})$.

\begin{figure}[t]
\centering
\includegraphics[width=\columnwidth]{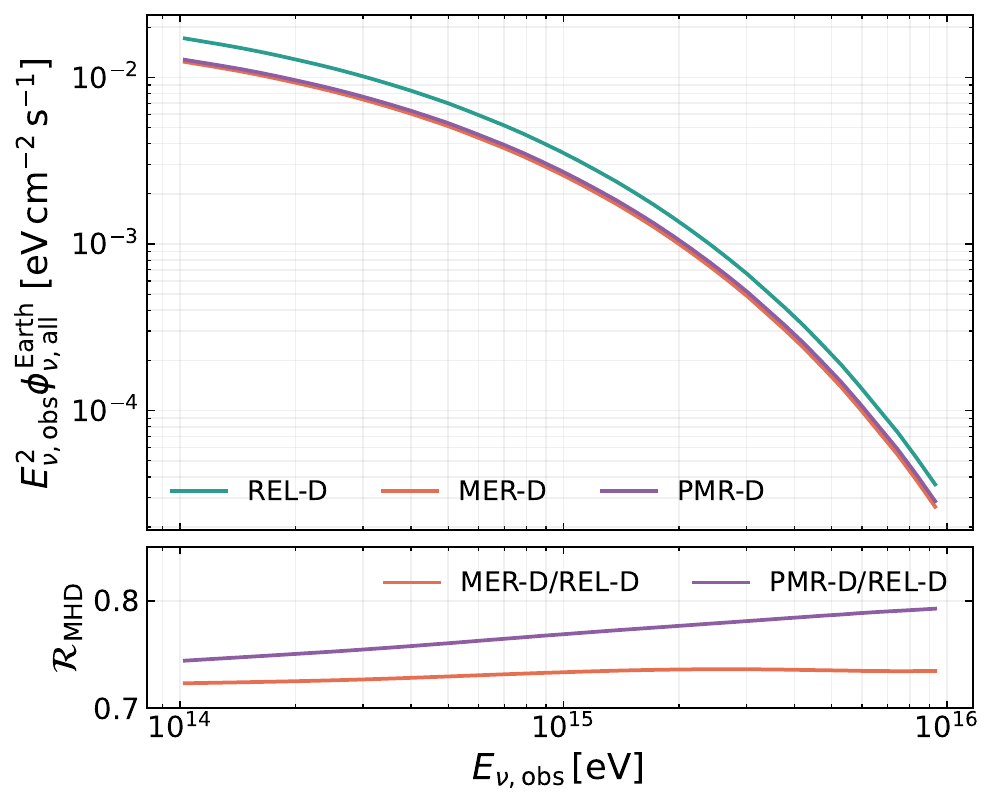}
\caption{Differential neutrino and antineutrino fluxes expected at Earth for \textsc{REL-D}, \textsc{MER-D}, and \textsc{PMR-D} (top panel), and the ratios of \textsc{MER-D} and \textsc{PMR-D} relative to \textsc{REL-D} (bottom panel). The results correspond to the emission produced within $R=2\,\mathrm{Mpc}$, assuming $\alpha=2.0$ and $E_{\rm cut}=10^{16}\,\mathrm{eV}$.}
\label{fig:mhd_environment_ratios}
\end{figure}

Figure~\ref{fig:mhd_environment_ratios} shows the fluxes of the three configurations and their ratios relative to \textsc{REL-D}.

The \textsc{REL-D} configuration produces the highest flux across the entire energy range analyzed, while \textsc{MER-D} and \textsc{PMR-D} remain close to each other and below it. The ratio of \textsc{MER-D} to \textsc{REL-D} varies little with energy, whereas the ratio of \textsc{PMR-D} to \textsc{REL-D} increases gradually, widening the small difference between the two configurations. Even so, these variations are smaller than the difference found between \textsc{REL-C} and \textsc{REL-D}. The values at selected energies are presented in Table~\ref{tab:energy_dependent_flux_ratios}.

\begin{table*}[t]
\centering
\caption{Ratios between the differential neutrino fluxes at four representative energies within the range analyzed in the observer frame. The values were obtained by logarithmic interpolation of the spectra, assuming $\alpha=2.0$ and $E_{\rm cut}=10^{16}\,\mathrm{eV}$.}
\label{tab:energy_dependent_flux_ratios}
\begin{tabular}{lccc}
\toprule
$E_{\nu,\rm obs}$ [$\mathrm{eV}$]
& \textsc{REL-D}/\textsc{REL-C}
& \textsc{MER-D}/\textsc{REL-D}
& \textsc{PMR-D}/\textsc{REL-D} \\
\midrule
$1.0\times10^{14}$ & $0.263$ & $0.723$ & $0.744$ \\
$5.0\times10^{14}$ & $0.279$ & $0.729$ & $0.760$ \\
$1.0\times10^{15}$ & $0.285$ & $0.733$ & $0.769$ \\
$5.0\times10^{15}$ & $0.301$ & $0.735$ & $0.787$ \\
\bottomrule
\end{tabular}
\end{table*}

\subsection{Emission Morphology and Angular Distribution of the Neutrino Flux}
\label{sec:results_morphology_anisotropy}

\begin{figure*}[t]
\centering
\includegraphics[trim={0 22 0 0}, clip, width=\textwidth]{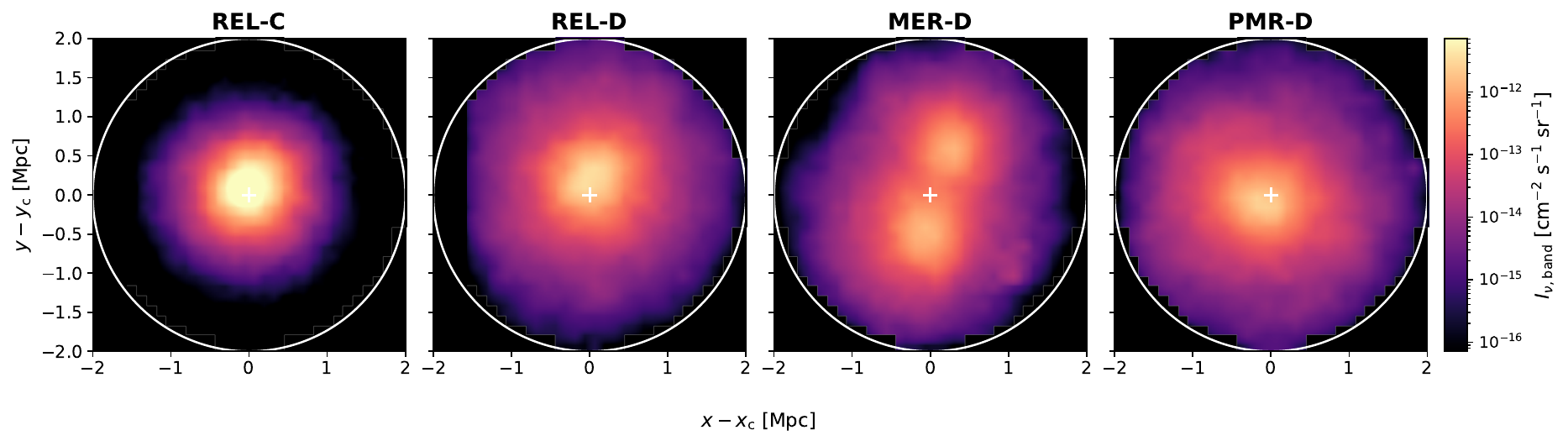}
\includegraphics[trim={0 0 0 19}, clip, width=\textwidth]{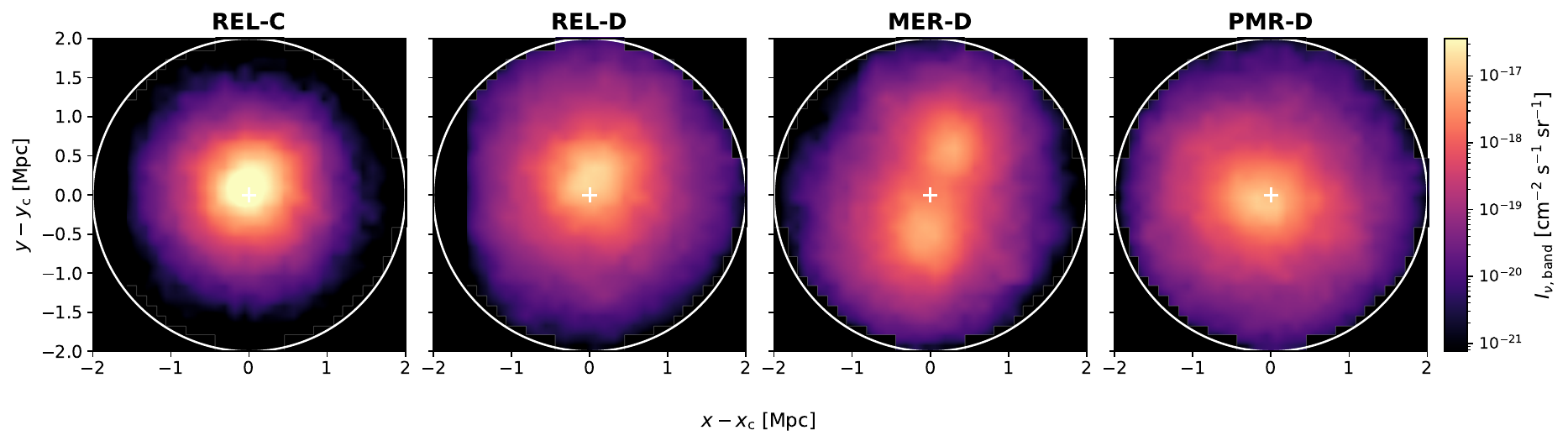}
\caption{Projected neutrino intensity for the four configurations between $0.1$ and $10\,\mathrm{PeV}$ (top panels) and between $10$ and $100\,\mathrm{PeV}$ (bottom panels). The projection is performed along the $z$ axis within $R=2\,\mathrm{Mpc}$, with the cross and circle marking the center and boundary of the analysis sphere, respectively. The intensity is expressed in $\mathrm{cm^{-2}\,s^{-1}\,sr^{-1}}$, using a common logarithmic scale for all configurations within each energy band.}
\label{fig:projected_neutrino_intensity_bands}
\end{figure*}

In Figure~\ref{fig:projected_neutrino_intensity_bands}, we compare the spatial distribution of the emission in the four configurations across two energy bands, from $0.1$ to $10\,\mathrm{PeV}$ and from $10$ to $100\,\mathrm{PeV}$.

The differences among the four configurations remain visible in both energy bands. In \textsc{REL-C}, the emission is more concentrated around the cluster center, whereas in \textsc{REL-D}, it extends over a broader region of the ICM. Among the extended-source configurations, \textsc{MER-D} shows a more irregular and fragmented emission pattern, while \textsc{PMR-D} traces a more continuous and elongated central structure. Thus, despite their similar integrated spectra, \textsc{MER-D} and \textsc{PMR-D} exhibit distinct spatial distributions.

\begin{figure*}[t]
\centering
\includegraphics[width=\textwidth]{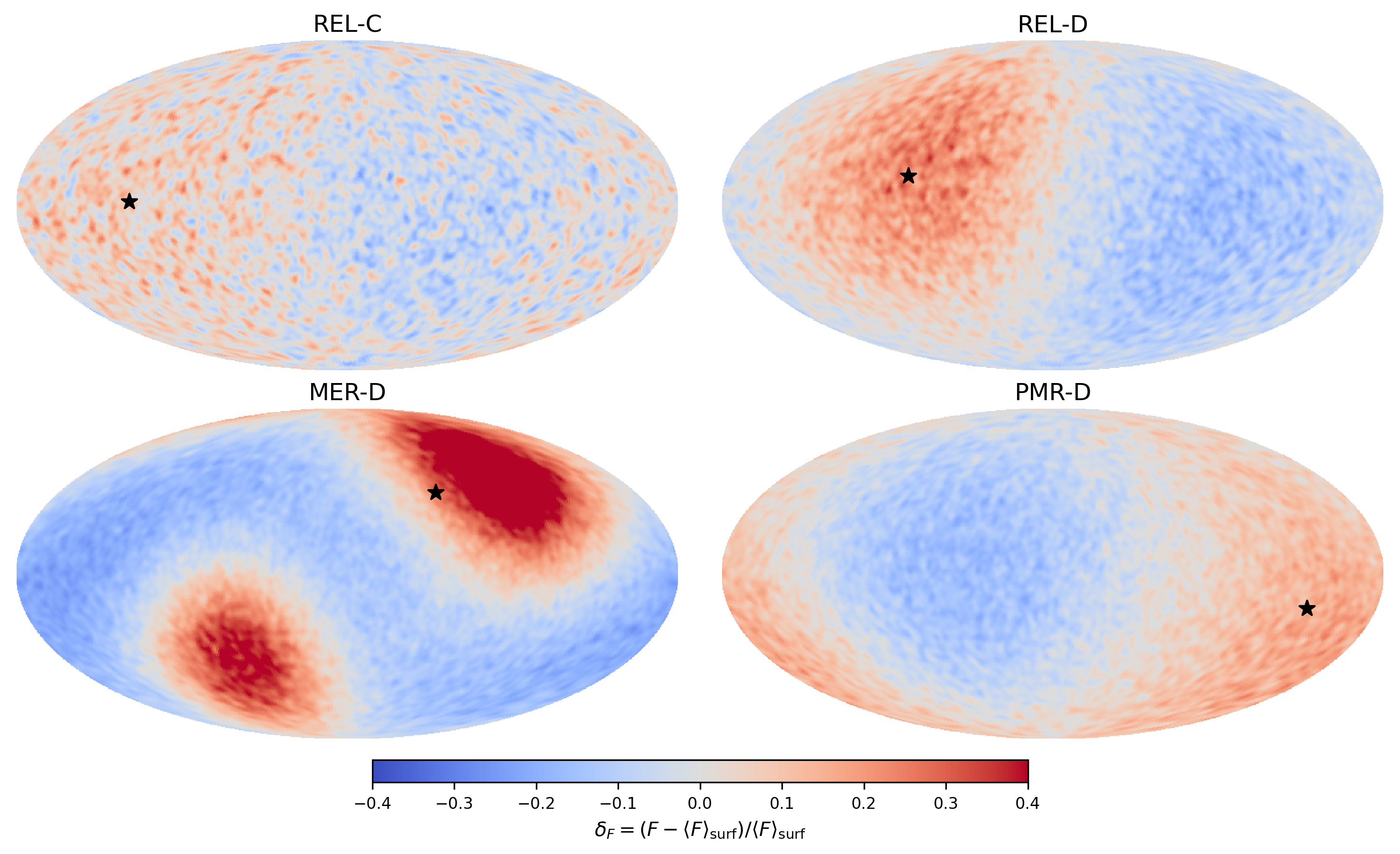}
\caption{\texttt{HEALPix} maps of the contrast in the normal component of the neutrino flux across a sphere of radius $R_{\rm surf}\simeq2\,\mathrm{Mpc}$. The contrast is defined as $\delta_F=(F_p-\langle F\rangle_{\rm surf})/\langle F\rangle_{\rm surf}$, where $F_p$ is the normal flux at pixel $p$, integrated over the energy range $10^{14}$--$10^{16}\,\mathrm{eV}$ (see Appendix~\ref{app:surface_flux}). 
In each panel, the star marks the direction in which the fitted dipole component reaches its maximum. For visualization, the maps were smoothed with a Gaussian filter of $\mathrm{FWHM}=3^\circ$. We calculated $A_{\rm dip}$ from the original maps.}
\label{fig:surface_flux_dipole}
\end{figure*}

When comparing the two energy bands, we find that the morphologies remain qualitatively similar, but the intensity between $10$ and $100\,\mathrm{PeV}$ is approximately five orders of magnitude lower than between $0.1$ and $10\,\mathrm{PeV}$, as expected for the fiducial proton spectrum with $E_{\rm cut}=10^{16}\,\mathrm{eV}$. In addition to the projected intensity, we analyze how the flux varies as it crosses an internal sphere of radius $R_{\rm surf}\simeq2\,\mathrm{Mpc}$. Figure~\ref{fig:surface_flux_dipole} shows the contrast in the normal component of this flux for the four configurations.

Table~\ref{tab:angular_flux_properties} lists the dipole amplitude, $A_{\rm dip}$, for each configuration.

\begin{table}[t]
\centering
\caption{Relative dipole amplitude, $A_{\rm dip}$, obtained for the angular distribution of the neutrino flux between $10^{14}$ and $10^{16}\,\mathrm{eV}$.}
\label{tab:angular_flux_properties}
\begin{tabular}{lc}
\toprule
Configuration & $A_{\rm dip}$ [\%] \\
\midrule
\textsc{REL-C} & $6.29$ \\
\textsc{REL-D} & $18.12$ \\
\textsc{MER-D} & $10.03$ \\
\textsc{PMR-D} & $15.96$ \\
\bottomrule
\end{tabular}
\end{table}

The values of $A_{\rm dip}$ do not follow the same ordering as the integrated spectra. \textsc{REL-C}, which produces the highest flux, has the smallest dipole amplitude. Within the same MHD environment, changing from central to extended injection increases $A_{\rm dip}$ by a factor of approximately $2.9$, with \textsc{REL-D} reaching the largest amplitude. Although \textsc{REL-C} has a smaller dipole amplitude than \textsc{MER-D}, both the MHD environment and the source geometry differ between these configurations. Among the extended-source configurations, \textsc{PMR-D} has a larger dipole amplitude than \textsc{MER-D}, despite their similar spectra. 

Despite its smaller dipole amplitude,
\textsc{MER-D} 
shows two coherent patches with $\delta_F\gtrsim0.4$ at nearly antipodal
positions on the sphere (Figure~\ref{fig:surface_flux_dipole}), where the surface passes closest to the two dense
gas cores of the merging substructures displaced from the adopted center
along the merger axis. Two antipodal enhancements contribute with opposite
signs to the dipole and largely cancel in the fit, while adding
constructively to the quadrupole, 
this pattern suggests a quadrupolar contribution, i.e.\ an axis along which the emission
preferentially leaves the cluster, rather than dipolar. The dipole
amplitudes in Table~\ref{tab:angular_flux_properties} therefore quantify
only the $\ell=1$ hemispheric imbalance and should be read together with
the maps.


\section{Discussion}
\label{sec:discussion}

Even with the same total cosmic-ray luminosity, $L_{\rm CR}$, the four configurations produce slightly different neutrino fluxes because the protons are injected into different regions and encounter different gas distributions during transport. Between \textsc{REL-C} and \textsc{REL-D}, only the spatial distribution of the sources changes within the same MHD environment. By contrast, when comparing \textsc{REL-D}, \textsc{MER-D}, and \textsc{PMR-D}, the gas and magnetic-field structures also change, as do the source positions, since they trace the baryonic density of each system.

\subsection{Effect of the Spatial Distribution of Sources and Energy Dependence}
\label{sec:discussion_source_geometry}

With all other conditions held fixed, the central source produces a neutrino flux approximately four times that of the extended-source configuration in the same MHD environment. Because all injection positions considered lie within $R=2\,\mathrm{Mpc}$, this difference does not arise from a different fraction of $L_{\rm CR}$ being injected within the aperture analyzed. The lower emission in \textsc{REL-D} may be associated with a smaller accumulation of protons within this volume, the gas densities encountered during transport, or a combination of these two effects. The integrated spectra, however, do not allow us to disentangle how much of this difference results from the residence time of the protons within the volume and how much is associated with the gas densities they encounter.

This dependence also appears in previous studies. \citet{hussain2021high} found a reduction in neutrino production when moving a point source toward the outer regions of the cluster, where the gas density is lower, and escape becomes more efficient. Similarly, \citet{murase2013galaxy} obtained stronger hadronic emission for a cosmic-ray population more concentrated in the central regions, while \citet{FangOlinto2016} showed that protons injected near accretion shocks can escape after only a few interactions. More recently, \citet{hussain2026} also linked the reduction in emission to the adoption of sources distributed according to the gas density. In that case, however, the MHD realization, normalization scheme, and cluster population also differ from the previous calculations, so the contribution of the source distribution is not evaluated in isolation. Despite the differences among their prescriptions, these studies also show that the source distribution can alter neutrino production, but they do not allow a direct comparison between the magnitude of this effect and the ratio obtained between \textsc{REL-C} and \textsc{REL-D}.

The difference between \textsc{REL-C} and \textsc{REL-D} decreases slightly with energy. This trend may be related to the dependence $\kappa\propto E_p^{1/3}$ adopted for diffusion, since higher-energy protons redistribute more rapidly throughout the ICM but also escape more easily \citep{FangOlinto2016,hussain2021high}. The integrated spectra do not allow us to determine which of these two effects dominates. Because the system remains far from the calorimetric regime, the emission continues to depend on the paths traveled by the protons through the ICM. The difference found between the two configurations is therefore specific to the environment, aperture, and transport model adopted in this work and should not be interpreted as a universal relation between central and extended sources.

\subsection{Differences among Environments with Extended Sources}
\label{sec:discussion_mhd_environments}

Neutrino production depends not only on the amount of protons and gas within the volume, but also on how strongly these two distributions overlap during transport. In the non-calorimetric regime considered here, the probability of interaction increases with the column of gas traversed by the protons. Because diffusion is more efficient along the magnetic field than perpendicular to it, the protons propagate preferentially following its geometry. Field lines that pass through denser regions favor hadronic interactions, whereas paths connecting these regions to the outer parts of the cluster facilitate escape. Within the prescription adopted here, this effect is geometric because the local magnetic-field strength does not explicitly alter the diffusion coefficients.

It is this interplay among gas, sources, and transport that distinguishes \textsc{REL-D}, \textsc{MER-D}, and \textsc{PMR-D}. Although the three configurations share the same cosmic-ray luminosity, injection spectrum, and diffusion prescription, the higher emission in \textsc{REL-D} is consistent with a more efficient overlap between the transported protons and the target gas in this environment. The integrated spectra, however, do not allow us to determine whether this difference arises primarily from the gas distribution, the location of the sources, or the paths defined by the magnetic-field geometry.

Mergers modify these conditions by compressing and displacing the gas and by reorganizing the magnetic field through shear motions and turbulence. Because the gas and magnetic field do not respond to these perturbations in the same way or on the same timescale, the instantaneous classification of a cluster as relaxed, merging, or post-merger does not by itself determine the efficiency of neutrino production \citep{dominguez2019dynamical}. The ordering found here, therefore, reflects the particular structures and histories of the three environments analyzed. Determining whether this behavior represents a trend associated with the dynamical evolution of galaxy clusters would require a larger cosmological sample tracked across different redshifts, allowing the emission to be compared before, during, and after merger events.

\subsection{Emission Morphology and Angular Distribution of the Neutrino Flux}
\label{sec:discussion_morphology_anisotropy}

The projected-intensity maps show that spectra, even when similar, can hide markedly different spatial distributions. This is evident in \textsc{MER-D} and \textsc{PMR-D}, which have similar production levels but distinct morphologies. While the emission in \textsc{MER-D} appears more fragmented, in \textsc{PMR-D} it traces a more continuous and elongated central structure. These differences remain visible in both energy bands analyzed, although the emission between $10$ and $100\,\mathrm{PeV}$ is much weaker, as expected from the cutoff adopted in the proton spectrum. The maps therefore retain a spatial memory of the transport, revealing where the protons encounter the target gas and produce neutrinos. This information is lost when the emission is integrated over the entire volume.

However, knowing where the emission is concentrated is only part of the story. The dipole completes this picture by showing whether the flux crosses the sphere with greater intensity along a particular direction. This contrast becomes especially clear when we compare \textsc{REL-C} and \textsc{REL-D}. Within the same MHD environment, moving from a central source to an extended-source population reduces the total neutrino production while increasing the dipole amplitude. Thus, the source geometry not only changes how much neutrino emission the cluster produces, but also leaves an imprint on how that emission crosses its boundary. The comparison between \textsc{MER-D} and \textsc{PMR-D} reinforces this result, since similar spectra can still exhibit distinct morphologies and dipole amplitudes.

Within the analysis sphere, the gas mass and magnetic energy, traced by $B^2$, vary with direction in all three environments, while the magnetic-field orientations are nearly isotropic overall. The neutrino dipole can reflect both where the target gas is concentrated and how the local magnetic-field geometry shapes the proton distribution through anisotropic diffusion. These two effects are coupled in our transport calculation.

If the magnetic field retains a preferred orientation from the uniform seed field, that alignment could influence how protons spread through the ICM and contribute to the dipole in the surface flux. Testing this possibility would require tracking the field orientation during cluster assembly. Because the dipole is calculated on an internal surface within the cluster, it describes the angular variation of the flux across that surface.

\subsection{Comparison with Previous Predictions and Observational Prospects}
\label{sec:discussion_icecube_population}

At $1~\mathrm{PeV}$, the values of $E_{\nu,\rm obs}^2\phi_\nu^{\rm Earth}$ predicted by the four configurations range from $2.6\times10^{-12}~\mathrm{GeV\,cm^{-2}\,s^{-1}}$ for \textsc{MER-D} to $1.2\times10^{-11}~\mathrm{GeV\,cm^{-2}\,s^{-1}}$ for \textsc{REL-C}. Neutrino fluxes of similar magnitude were obtained for the Coma cluster by \citet{nishiwaki2021}, who constrained the cosmic-ray proton population content with the observed radio halo. In their model, the radio emission arises from both primary electrons and secondary electrons produced in $pp$ collisions. The proton normalization, and hence the neutrino flux, therefore depends on the assumed ratio $f_{\rm ep}$ between the injection rates of primary electrons and protons. For $\alpha=2.0$ and $f_{\rm ep}=0.01$, they obtained $2.4\times10^{-12}~\mathrm{GeV\,cm^{-2}\,s^{-1}}$ before turbulent reacceleration (\textit{radio-quiet} state) and $5.7\times10^{-11}~\mathrm{GeV\,cm^{-2}\,s^{-1}}$ after it (\textit{radio-loud} state). Our fluxes fall within this range. Because the radio data constrain the protons only through the secondary-electron contribution, this agreement should be interpreted as a consistency check of order of magnitude rather than as an observational constraint. The two calculations also differ in the cosmic-ray normalization, the inclusion of turbulent reacceleration, and the adopted proton spectral cutoff.

The same $pp$ interactions responsible for the neutrino emission in our models also produce gamma rays. Gamma-ray observations could therefore constrain the proton normalization more directly than the radio data. A comparison with the \textit{Fermi}-LAT upper limits for Coma \citep{ackermann2016coma} will require calculating the gamma-ray flux from our reconstructed proton populations in the energy range covered by that analysis, a calculation that we defer to   future work.

\citet{hussain2026} calculated the neutrino emission from MHD simulations using Monte Carlo cosmic-ray transport and extended sources that follow the gas density. For their cluster with  $M\sim10^{15}\,M_\odot$ at a comoving distance of $100\,\mathrm{Mpc}$, the predicted flux is lower than those obtained for our extended-source configurations over the overlapping energy range. Their cosmic-ray population, however is normalized to a fixed fraction of the cluster thermal energy, whereas ours is reconstructed from continuous injection at a fixed luminosity. The lower flux therefore cannot be attributed to the source distribution alone, since the MHD environments and transport prescriptions also differ.

The IceCube stacking analysis of \citet{Abbasi2022} combined 1094 clusters from the \textit{Planck} catalog and placed upper limits on the cumulative neutrino emission from the cluster population. Because we calculate the flux of each configuration for a single cluster placed at the distance of Coma, applying these limits would require modeling the combined flux from the clusters in the sample.


\section{Conclusions}
\label{sec:conclusions}

In this work, we investigated cosmic-ray transport and neutrino production in three-dimensional MHD environments representing relaxed (REL), merging (MER), and post-merger (PMR) galaxy clusters. In all configurations, the total cosmic-ray luminosity, injection spectrum, and transport prescription were kept fixed. In the relaxed environment, the differential neutrino flux from the idealized central source is approximately four times that from the extended-source population over the energy range analyzed. The comparison between \textsc{REL-C} and \textsc{REL-D} serves as a sensitivity test of the adopted source prescription within the same MHD environment. We considered extended-source populations whose positions trace the baryonic matter distribution in the three environments and used a central source in the relaxed environment as an idealized reference case.

Among the extended-source configurations, \textsc{REL-D} produces the highest neutrino flux,  while the spectra of \textsc{MER-D} and \textsc{PMR-D} remain close. Because the gas distribution, magnetic-field geometry, and source positions vary simultaneously, this ordering is specific to the three environments studied. To determine how neutrino emission varies with cluster dynamical state, we would need to follow a larger sample of clusters through different stages of evolution.

In the projected-intensity maps, the emission is more fragmented in \textsc{MER-D}, while in \textsc{PMR-D} it traces a more continuous and elongated central structure. In the relaxed environment, changing from central to extended injection reduces the neutrino flux at Earth and increases the dipole amplitude of the flux across the analysis sphere by a factor of approximately $2.9$.

Taken together, the integrated spectra, projected maps, and angular distributions show that the three-dimensional structure of the ICM and the adopted source prescription leave complementary signatures in the normalization and morphology of the predicted neutrino emission. To estimate the contribution of galaxy clusters to the diffuse neutrino flux, we would need a larger sample and a prescription that relates $L_{\rm CR}$ to the properties of each cluster. Using the same source and transport models, we could also calculate the associated gamma-ray emission and compare it with observations.

\section*{Data availability}
The simulated data generated during this study are available upon request to the authors.

\section*{Acknowledgements}
SAF acknowledges financial support from the São Paulo Research Foundation (FAPESP) through fellowships 2019/04992-4 and 2023/02753-8, and support for her research stay in Madrid from CAPES through the PrInt programme (grant No.~88887.886511/2023-00), the ``la Caixa'' Foundation (ID 100010434), and the European Union's Horizon 2020 research and innovation programme under the Marie Skłodowska-Curie grant agreement No.~847648, fellowship code LCF/BQ/PI21/11830030. SAF also thanks the \textsc{DAMASCO} group (DArk Matter, AStroparticles and COsmology) at the Instituto de Física Teórica (IFT UAM-CSIC) for its warm hospitality during her research stay in Madrid and for the discussions that contributed to the development of this work. EMdGDP also acknowledges support from FAPESP (grants 2013/10559-5 and 2021/02120-0) and the Brazilian National Council for Scientific and Technological Development (CNPq; grant 308643/2017-8). The simulations presented in this work were performed on the computing cluster of the High-Energy Astrophysics and Plasma Group (GAPAE), acquired with support from FAPESP (grant 2013/10559-5). RAB acknowledges financial support from FAPESP (grant 2025/10607-7) and, during the early stages of this work, from the Agence Nationale de la Recherche (ANR; project ANR-23-CPJ1-0103-01).



\appendix

\section{Reconstruction and Spatial Evolution of the Proton Population}
\label{app:proton_population_reconstruction}

At each propagation time $t_k$, the histogram $H_k(E_m,\mathbf{x}_i)$ contains the positions, energies, and statistical weights of the protons that remain within $R=2\,\mathrm{Mpc}$ at the end of the corresponding propagation run. Intermediate states along the particle trajectories are not included. The histograms are constructed on a uniform grid of $32^3$ voxels covering a cube of side length $4\,\mathrm{Mpc}$, which gives a linear voxel size of $125\,\mathrm{kpc}$. We do not normalize the histograms separately, so the variation in the total statistical weight of the proton population with propagation time is preserved.

Because the times $t_k$ are not equally spaced, the temporal weights used in Equation~\eqref{eq:continuous_population} are
\begin{equation}
\omega_k^{(t)}
=
\begin{cases}
\dfrac{t_2-t_1}{2}, & k=1, \\[4pt]
\dfrac{t_{k+1}-t_{k-1}}{2}, & 1<k<N, \\[4pt]
\dfrac{t_N-t_{N-1}}{2}, & k=N.
\end{cases}
\label{eq:temporal_weights}
\end{equation}

The first set of states corresponds to $\ell_1=1\,\mathrm{Mpc}$ and $t_{\min}=\ell_1/c\simeq3.3\,\mathrm{Myr}$. This is the earliest time available for the reconstruction and does not represent the physical onset of the emission. The final set corresponds to $\ell_N=3000\,\mathrm{Mpc}$ and $t_{\max}\simeq9.8\,\mathrm{Gyr}$, the maximum proton propagation time included in the reconstruction for continuous injection. We keep the gas and magnetic-field distributions fixed throughout this interval. For protons that propagate for several Gyr, this approximation neglects changes in the cluster environment since injection, particularly in merging and post-merger systems.

\begin{figure*}[t]
\centering
\includegraphics[width=1.0\textwidth]{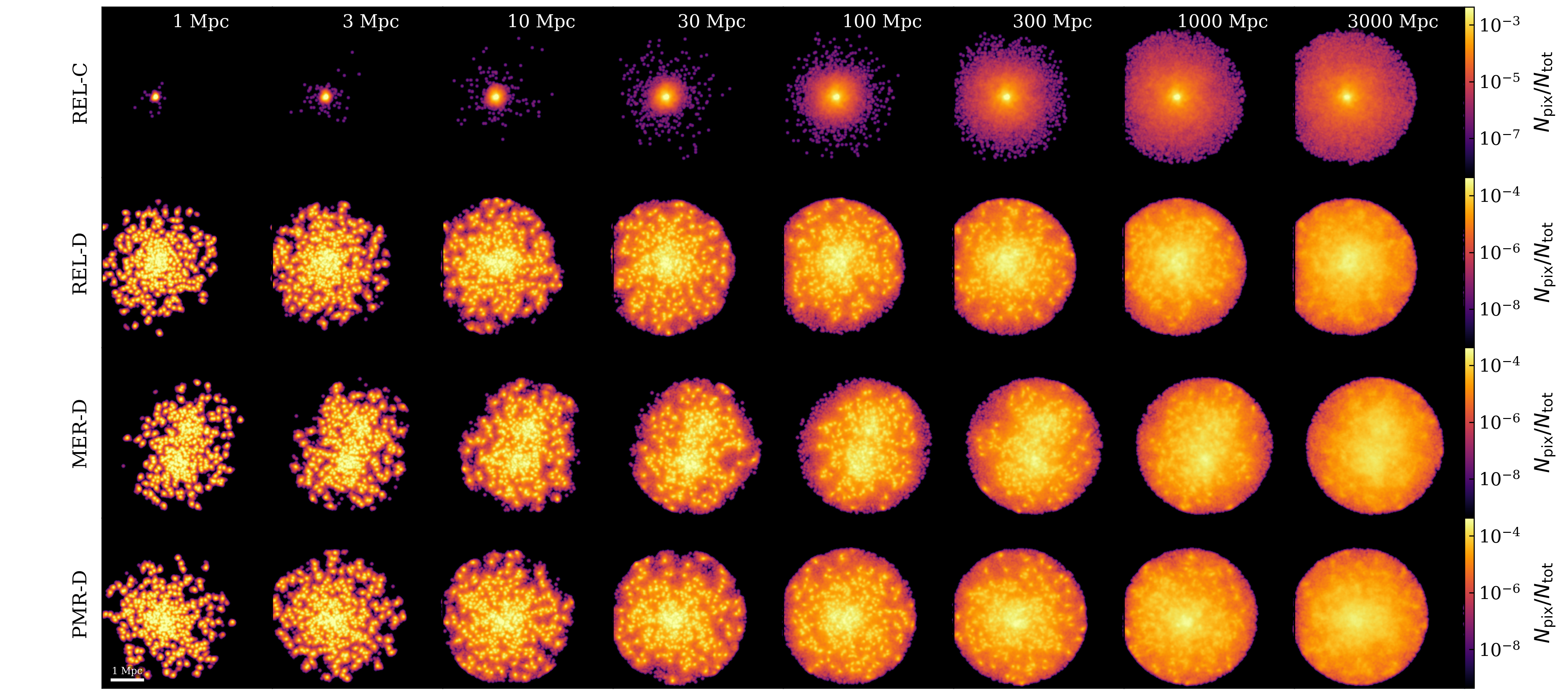}
\caption{Evolution of the projected distributions of proton states within $r\leq2\,\mathrm{Mpc}$, integrated over energy. The columns indicate the accumulated propagation length, $\ell_k$, while the rows show \textsc{REL-C}, \textsc{REL-D}, \textsc{MER-D}, and \textsc{PMR-D}. The colors represent the number of accepted states per pixel and follow an independent logarithmic scale in each row, so that only the spatial evolution within the same configuration can be compared. To facilitate visualization, the maps were smoothed with a Gaussian filter of $\sigma=1$ pixel.}
\label{fig:cr_propagation_states2Mpc}
\end{figure*}

To illustrate how the protons spread throughout the ICM during transport, Figure~\ref{fig:cr_propagation_states2Mpc} shows the states recorded for the four configurations. These maps were constructed from an auxiliary sample used only for this visualization and do not enter the reconstruction of $n_p(E,\mathbf{x})$ or the calculation of the neutrino emissivity.

\section{Dependence of the Flux on the Injection Parameters}
\label{app:injection_parameter_dependence}

\begin{figure*}[t]
\centering
\includegraphics[width=0.70\textwidth]{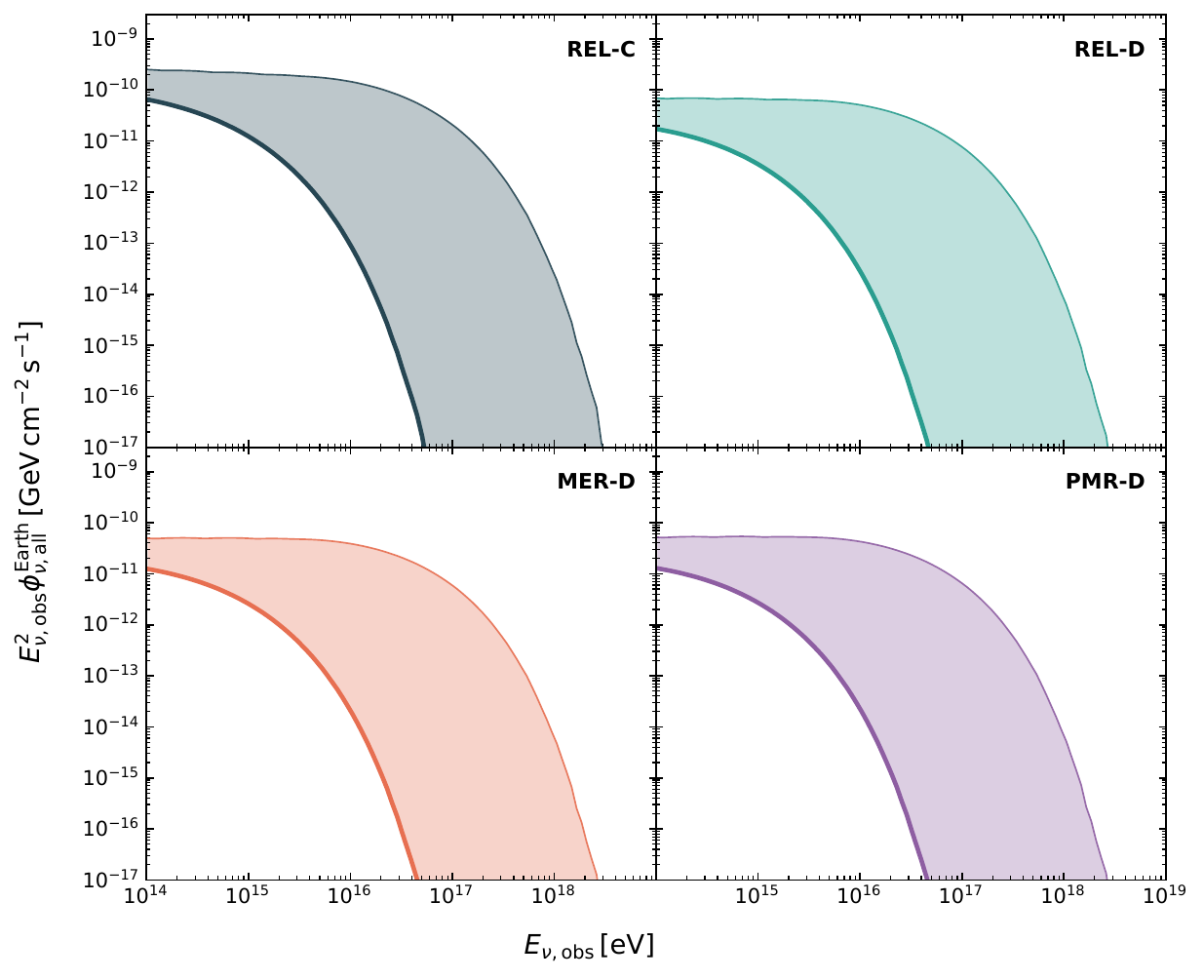}
\caption{Total neutrino and antineutrino flux expected at Earth for different injection parameters. The solid line corresponds to the fiducial case, with $\alpha=2.0$ and $E_{\rm cut}=10^{16}\,\mathrm{eV}$, while the shaded regions span the fluxes obtained for $1.5\leq\alpha\leq2.0$ and $10^{16}\leq E_{\rm cut}/\mathrm{eV}\leq5\times10^{17}$. The total luminosity $L_{\rm CR}$ is kept fixed for all combinations.}
\label{fig:injection_parameter_dependence}
\end{figure*}

In addition to the fiducial case, we evaluate how the flux expected at Earth varies with $\alpha$ and $E_{\rm cut}$ while keeping $L_{\rm CR}$ fixed. Because this luminosity does not change, varying these parameters redistributes the injected power across different energies. Figure~\ref{fig:injection_parameter_dependence} shows the fluxes obtained for all combinations considered.

\section{Post-processing Grid Convergence}
\label{app:postprocessing_convergence}

To assess how the spatial resolution of the post-processing affects the integrated spectra, we repeat the reconstruction using grids of $16^3$, $32^3$, and $64^3$ voxels, corresponding to spatial resolutions of $250$, $125$, and $62.5\,\mathrm{kpc}$, respectively. In all cases, we use the same proton states and vary only the grid employed to reconstruct $n_p(E,\mathbf{x})$, sample $n_{\rm H}(\mathbf{x})$, and calculate the emissivity.

\begin{figure*}[t]
\centering
\includegraphics[width=0.7\textwidth]{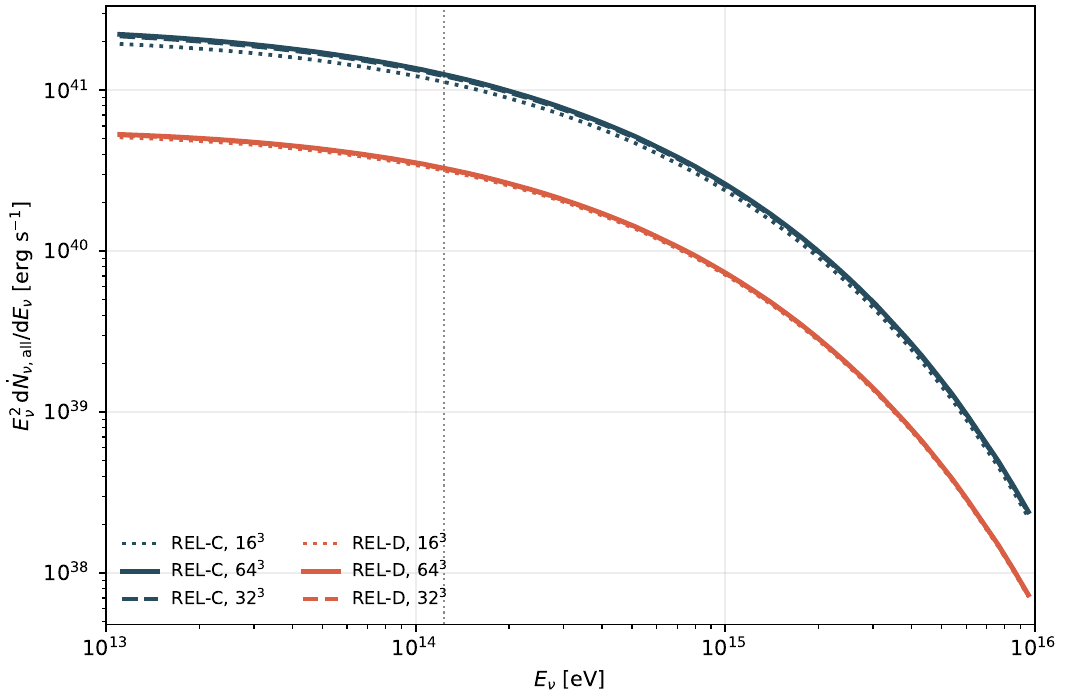}
\caption{Post-processing grid convergence test for \textsc{REL-C} and \textsc{REL-D}. The curves show the neutrino spectral power integrated within $R=2\,\mathrm{Mpc}$ for grids of $16^3$, $32^3$, and $64^3$ voxels. The colors distinguish the two configurations, while the line styles indicate the different spatial resolutions.}
\label{fig:postprocessing_grid_convergence}
\end{figure*}

The largest differences appear for the $16^3$ grid, particularly in \textsc{REL-C}, whereas the spectra obtained with the $32^3$ and $64^3$ grids remain close. We therefore adopt the $32^3$ grid as the fiducial resolution for calculating the integrated spectra and their ratios. The test uses the same proton states, input catalog, and transport products at all resolutions, with only the spatial grid used in the post-processing being changed. This comparison uses $256$ neutrino energy bins and the transport products corresponding to a propagation length of $3000\,\mathrm{Mpc}$.

\section{Construction of the Neutrino Maps}
\label{app:neutrino_maps}

The projected-intensity maps show the spatial distribution of the emission in a fixed projection of the cluster. The surface-flux maps, in turn, characterize how this emission crosses different regions of the surface enclosing the volume analyzed.

\subsection{Projected Intensity}
\label{app:projected_intensity}

For an energy band $[E_1,E_2]$, we define
\begin{equation}
q_{\nu,\mathrm{band}}(\mathbf{x})
=
\int_{E_1}^{E_2}q_{\nu}(E_\nu,\mathbf{x})\,\mathrm{d}E_\nu.
\label{eq:band_integrated_emissivity}
\end{equation}

Because the emissivity is integrated over all directions, the projected intensity along the $z$ axis is
\begin{equation}
I_{\nu,\mathrm{band}}(x,y)
=
\int_{r\leq R}
\frac{q_{\nu,\mathrm{band}}(x,y,z)}{4\pi}\,\mathrm{d}z,
\label{eq:projected_neutrino_intensity}
\end{equation}
expressed in $\mathrm{cm^{-2}\,s^{-1}\,sr^{-1}}$.

\subsection{Angular Distribution of the Flux over the Analysis Sphere}
\label{app:surface_flux}

Each pixel $p$ on the surface is located at
\begin{equation}
\mathbf{r}_p=R_{\rm surf}\hat{\mathbf{n}}_p,
\end{equation}
where $\hat{\mathbf{n}}_p$ points outward from the sphere. For the integration directions that point inward, we define
\begin{equation}
\hat{\boldsymbol{\ell}}_{\rm in}\cdot\hat{\mathbf{n}}_p<0,
\qquad
\mu=-\hat{\boldsymbol{\ell}}_{\rm in}\cdot\hat{\mathbf{n}}_p>0.
\end{equation}
The chord length within the sphere is $2R_{\rm surf}\mu$, and the intensity associated with a given direction is
\begin{equation}
I_p(\hat{\boldsymbol{\ell}}_{\rm in})
=
\int_0^{2R_{\rm surf}\mu}
\frac{q_{\nu,\mathrm{band}}
(\mathbf{r}_p+s\hat{\boldsymbol{\ell}}_{\rm in})}{4\pi}\,\mathrm{d}s.
\label{eq:surface_directional_intensity}
\end{equation}

The normal component of the flux is then
\begin{equation}
F_p
=
\int_{\Omega_{\rm in}}
I_p(\hat{\boldsymbol{\ell}}_{\rm in})\,\mu\,\mathrm{d}\Omega
\simeq
\frac{2\pi}{N_{\rm LOS}}
\sum_{j=1}^{N_{\rm LOS}}
I_p(\hat{\boldsymbol{\ell}}_{{\rm in},j})\,\mu_j.
\label{eq:surface_normal_flux}
\end{equation}

We define the contrast relative to the mean flux over the surface as
\begin{equation}
\delta_F(\hat{\mathbf{n}}_p)
=
\frac{F_p-\langle F\rangle_{\rm surf}}
{\langle F\rangle_{\rm surf}},
\qquad
\langle F\rangle_{\rm surf}
=\frac{1}{N_{\rm pix}}\sum_pF_p.
\label{eq:surface_flux_contrast}
\end{equation}
Because the \texttt{HEALPix} pixels have equal areas, the surface average is obtained directly by averaging the values of $F_p$.

Using the directions of the \texttt{HEALPix} pixels, we fit monopole and dipole components to the map,
\begin{align}
F_p^{\rm fit}&=F_0+\mathbf{d}\cdot\hat{\mathbf{n}}_p,
\label{eq:surface_dipole_fit}\\
A_{\rm dip}&=\frac{|\mathbf{d}|}{F_0}.
\label{eq:surface_dipole_amplitude}
\end{align}

For visualization, the maps are smoothed with a Gaussian filter of $\mathrm{FWHM}=3^\circ$. The amplitude $A_{\rm dip}$ is calculated from the original maps.

\newpage

\bibliography{sample631}{}

@ARTICLE{hussain_2024,
       author = {{Hussain}, Saqib and {de Gouveia Dal Pino}, Elisabete M. and {Pagliaroli}, Giulia},
        title = "{Neutrinos and Gamma Rays from Galaxy Clusters Constrained by the Upper Limits of IceCube}",
      journal = {\apj},
         year = 2024,
        month = jan,
       volume = {960},
       number = {2},
          eid = {124},
        pages = {124},
          doi = {10.3847/1538-4357/ad10a6},
archivePrefix = {arXiv},
       eprint = {2309.03372},
 primaryClass = {astro-ph.HE},
       adsurl = {https://ui.adsabs.harvard.edu/abs/2024ApJ...960..124H}
}

@ARTICLE{hussainetal2023,
   author = {{Hussain}, Saqib and {Alves Batista}, Rafael and {de Gouveia Dal Pino}, Elisabete M. and {Dolag}, Klaus},
  title = "{The diffuse gamma-ray flux from clusters of galaxies}",
  journal = {Nature Communications},
   year = 2023,
  month = apr,
   volume = {14},
  eid = {2486},
  pages = {2486},
  doi = {10.1038/s41467-023-38226-w},
archivePrefix = {arXiv},
   eprint = {2203.01260},
 primaryClass = {astro-ph.HE},
   adsurl = {https://ui.adsabs.harvard.edu/abs/2023NatCo..14.2486H}
}

@article{carilli2002cluster,
  title={Cluster magnetic fields},
  author={Carilli, CL and Taylor, GB},
  journal={Annual Review of Astronomy and Astrophysics},
  volume={40},
  number={1},
  pages={319--348},
  year={2002},
  publisher={Annual Reviews 4139 El Camino Way, PO Box 10139, Palo Alto, CA 94303-0139, USA}
}

@article{brunetti2014cosmic,
  title={Cosmic rays in galaxy clusters and their nonthermal emission},
  author={Brunetti, Gianfranco and Jones, Thomas W},
  journal={International Journal of Modern Physics D},
  volume={23},
  number={04},
  pages={1430007},
  year={2014},
  publisher={World Scientific}
}

@article{vazza2018resolved,
  title={Resolved magnetic dynamo action in the simulated intracluster medium},
  author={Vazza, Franco and Brunetti, Gianfranco and Br{\"u}ggen, M and Bonafede, Annalisa},
  journal={Monthly Notices of the Royal Astronomical Society},
  volume={474},
  number={2},
  pages={1672--1687},
  year={2018},
  publisher={Oxford University Press}
}

@article{feretti2012clusters,
  title={Clusters of galaxies: observational properties of the diffuse radio emission},
  author={Feretti, Luigina and Giovannini, Gabriele and Govoni, Federica and Murgia, Matteo},
  journal={The Astronomy and Astrophysics Review},
  volume={20},
  pages={1--60},
  year={2012},
  publisher={Springer}
}

@article{sarazin1986x,
  title={X-ray emission from clusters of galaxies},
  author={Sarazin, Craig L},
  journal={Reviews of Modern Physics},
  volume={58},
  number={1},
  pages={1},
  year={1986},
  publisher={APS}
}

@article{govoni2017sardinia,
  title={Sardinia Radio Telescope observations of Abell 194-the intra-cluster magnetic field power spectrum},
  author={Govoni, FEDERICA and Murgia, MATTEO and Vacca, VALENTINA and Loi, F and Girardi, M and Gastaldello, FABIO and Giovannini, G and Feretti, L and Paladino, Rosita and Carretti, ETTORE and others},
  journal={Astronomy \& Astrophysics},
  volume={603},
  pages={A122},
  year={2017},
  publisher={EDP Sciences}
}

@article{dominguez2019dynamical,
  title={Dynamical evolution of magnetic fields in the intracluster medium},
  author={Dom{\'\i}nguez-Fern{\'a}ndez, Paola and Vazza, Franco and Br{\"u}ggen, Marcus and Brunetti, Gianfranco},
  journal={Monthly Notices of the Royal Astronomical Society},
  volume={486},
  number={1},
  pages={623--638},
  year={2019},
  publisher={Oxford University Press}
}

@article{bryan2014enzo,
  title={Enzo: An adaptive mesh refinement code for astrophysics},
  author={Bryan, Greg L and Norman, Michael L and O'Shea, Brian W and Abel, Tom and Wise, John H and Turk, Matthew J and Reynolds, Daniel R and Collins, David C and Wang, Peng and Skillman, Samuel W and others},
  journal={The Astrophysical Journal Supplement Series},
  volume={211},
  number={2},
  pages={19},
  year={2014},
  publisher={IOP Publishing}
}

@article{Aartsen2017,
  author  = {Aartsen, M. G. and others},
  title   = {Observation and Characterization of the Astrophysical Neutrino Flux
   from the Northern Sky with IceCube},
  journal = {Astrophysical Journal},
  year  = {2017},
  volume  = {833},
  number  = {1},
  pages   = {3}
}

@article{Aartsen2020,
  author  = {Aartsen, M. G. and others},
  title   = {Characteristics of the Diffuse Astrophysical Electron and Tau
   Neutrino Flux with IceCube},
  journal = {Physical Review Letters},
  year  = {2020},
  volume  = {125},
  number  = {12},
  pages   = {121104}
}

@article{FangMurase2018,
  author  = {Fang, Ke and Murase, Kohta},
  title   = {Linking High-Energy Cosmic Particles by Black Hole Jets Embedded in
   Large-Scale Structures},
  journal = {Nature Physics},
  year  = {2018},
  volume  = {14},
  pages   = {396--398}
}

@article{Murase2008,
  author  = {Murase, Kohta and Inoue, Susumu and Nagataki, Shigehiro},
  title   = {Cosmic Rays Above the Second Knee from Clusters of Galaxies and
   Their Signatures},
  journal = {Astrophysical Journal},
  year  = {2008},
  volume  = {689},
  pages   = {L105--L108}
}

@article{FangOlinto2016,
  author  = {Fang, Ke and Olinto, Angela V.},
  title   = {High-Energy Neutrinos from Sources in Clusters of Galaxies},
  journal = {Astrophysical Journal},
  year  = {2016},
  volume  = {828},
  pages   = {37}
}

@article{Saldana2021,
  author  = {Saldana-Lopez, Alberto and Dom{\'\i}nguez, Alberto and
   P{\'e}rez-Gonz{\'a}lez, Pablo G. and others},
  title   = {An Observational Determination of the Evolving Extragalactic
   Background Light from the Multiwavelength {HST}/{CANDELS} Survey},
  journal = {Monthly Notices of the Royal Astronomical Society},
  year  = {2021},
  volume  = {507},
  pages   = {5144--5160}
}

@article{Abbasi2022,
  author  = {Abbasi, R. and others},
  title   = {Stacked Search for Neutrinos from Galaxy Clusters with IceCube},
  journal = {Astrophysical Journal},
  year  = {2022},
  volume  = {938},
  number  = {1},
  pages   = {8}
}

@article{batista2022crpropa,
  title={CRPropa 3.2—an advanced framework for high-energy particle propagation in extragalactic and galactic spaces},
  author={Alves Batista, Rafael and Tjus, Julia Becker and D{\"o}rner, Julien and Dundovic, Andrej and Eichmann, Bj{\"o}rn and Frie, Antonius and Heiter, Christopher and Hoerbe, Mario R and Kampert, Karl-Heinz and Merten, Lukas and others},
  journal={Journal of Cosmology and Astroparticle Physics},
  volume={2022},
  number={09},
  pages={035},
  year={2022},
  publisher={IOP Publishing},
  doi={10.1088/1475-7516/2022/09/035}
}

@article{vikhlinin2006chandra,
  title={Chandra sample of nearby relaxed galaxy clusters: Mass, gas fraction, and mass-temperature relation},
  author={Vikhlinin, Alexey and Kravtsov, Al and Forman, W and Jones, C and Markevitch, M and Murray, SS and Van Speybroeck, L},
  journal={The Astrophysical Journal},
  volume={640},
  number={2},
  pages={691},
  year={2006},
  publisher={IOP Publishing}
}

@article{vazza2013clumping,
  author  = {Vazza, F. and Eckert, D. and Simionescu, A. and Br{\"u}ggen, M. and Ettori, S.},
  title   = {Properties of gas clumps and gas clumping factor in the intra-cluster medium},
  journal = {Monthly Notices of the Royal Astronomical Society},
  volume  = {429},
  pages   = {799--814},
  year  = {2013},
  doi   = {10.1093/mnras/sts375}
}

@article{bonafede2010galaxy,
  title={Galaxy cluster magnetic fields from radio polarized emission},
  author={Bonafede, Annalisa and Feretti, L and Murgia, M and Govoni, F and Giovannini, G and Vacca, V},
  journal={arXiv preprint arXiv:1009.1233},
  year={2010}
}

@article{batista2016crpropa,
  title={CRPropa 3—a public astrophysical simulation framework for propagating extraterrestrial ultra-high energy particles},
  author={Alves Batista, Rafael and Dundovic, Andrej and Erdmann, Martin and Kampert, Karl-Heinz and Kuempel, Daniel and Mueller, Gero and Sigl, Guenter and van Vliet, Arjen and Walz, David and Winchen, Tobias},
  journal={Journal of Cosmology and Astroparticle Physics},
  volume={2016},
  number={05},
  pages={038},
  year={2016},
  publisher={IOP Publishing},
  doi = {10.1088/1475-7516/2016/05/038}
}

@article{hussain2021high,
  title={High-energy neutrino production in clusters of galaxies},
  author={Hussain, Saqib and Alves Batista, Rafael and de Gouveia Dal Pino, Elisabete M and Dolag, Klaus},
  journal={Monthly Notices of the Royal Astronomical Society},
  volume={507},
  number={2},
  pages={1762--1774},
  year={2021},
  doi={10.1093/mnras/stab1804},
  archivePrefix={arXiv},
  eprint={2101.07702},
  publisher={Oxford University Press}
}

@article{walker2019physics,
  title={The physics of galaxy cluster outskirts},
  author={Walker, Stephen and Simionescu, Aurora and Nagai, Daisuke and Okabe, Nobuhiro and Eckert, Dominique and Mroczkowski, Tony and Akamatsu, Hiroki and Ettori, Stefano and Ghirardini, Vittorio},
  journal={Space Science Reviews},
  volume={215},
  number={1},
  pages={7},
  year={2019},
  publisher={Springer}
}

@article{bohringer2010,
  title={X-ray spectroscopy of galaxy clusters: studying astrophysical processes in the largest celestial laboratories},
  author={B{\"o}hringer, Hans and Werner, Norbert},
  journal={The Astronomy and Astrophysics Review},
  volume={18},
  number={1},
  pages={127--196},
  year={2010},
  publisher={Springer}
}

@article{croston2008,
  author  = {Croston, J. H. and Pratt, G. W. and B{\"o}hringer, H. and Arnaud, M. and Pointecouteau, E. and Ponman, T. J. and Sanderson, A. J. R. and Temple, R. F. and Bower, R. G. and Donahue, M.},
  title   = {Galaxy-cluster gas-density distributions of the Representative XMM-Newton Cluster Structure Survey (REXCESS)},
  journal = {Astronomy and Astrophysics},
  year  = {2008},
  volume  = {487},
  number  = {2},
  pages   = {431--443},
  doi   = {10.1051/0004-6361:20079259}
}

@article{eckert2013,
  author  = {Eckert, D. and Ettori, S. and Molendi, S. and Vazza, F. and Paltani, S.},
  title   = {The X-ray/SZ view of the virial region. II. Gas mass fraction},
  journal = {Astronomy and Astrophysics},
  year  = {2013},
  volume  = {551},
  pages   = {A23},
  doi   = {10.1051/0004-6361/201220403},
  url   = {https://doi.org/10.1051/0004-6361/201220403}
}

@article{berezinsky1997,
  title={Clusters of galaxies as storage room for cosmic rays},
  author={Berezinsky, V. S. and Blasi, P. and Ptuskin, V. S.},
  journal={The Astrophysical Journal},
  volume={487},
  pages={529},
  year={1997}
}

@article{ackermann2014clusters,
  title={Search for Cosmic-Ray-induced Gamma-Ray Emission in Galaxy Clusters},
  author={Ackermann, M. and Ajello, M. and Albert, A. and Allafort, A. and Atwood, W. B. and Baldini, L. and Ballet, J. and Barbiellini, G. and Bastieri, D. and Bechtol, K. and others},
  journal={The Astrophysical Journal},
  volume={787},
  number={1},
  pages={18},
  year={2014},
  doi={10.1088/0004-637X/787/1/18}
}

@article{ackermann2016coma,
  title={Search for Gamma-Ray Emission from the Coma Cluster with Six Years of Fermi-LAT Data},
  author={Ackermann, M. and Ajello, M. and Albert, A. and Atwood, W. B. and Baldini, L. and Ballet, J. and Barbiellini, G. and Bastieri, D. and Bellazzini, R. and Bissaldi, E. and others},
  journal={The Astrophysical Journal},
  volume={819},
  number={2},
  pages={149},
  year={2016},
  doi={10.3847/0004-637X/819/2/149},
  archivePrefix={arXiv},
  eprint={1507.08995}
}

@article{cao2025lhaaso,
  title={Constraining the Cosmic-Ray Energy Based on Observations of Nearby Galaxy Clusters by LHAASO},
  author={Cao, Zhen and others},
  journal={The Astrophysical Journal Letters},
  volume={982},
  pages={L19},
  year={2025},
  doi={10.3847/2041-8213/adb97d}
}

@article{hussain2026,
  title={High-energy Multi-messenger Emission from Galaxy Clusters in the Local Universe},
  author={Hussain, Saqib and Zaharijas, Gabrijela and Dolag, Klaus},
  journal={arXiv preprint arXiv:2605.11858},
  year={2026},
  archivePrefix={arXiv},
  eprint={2605.11858}
}

@article{kelner2006energy,
  title={Energy spectra of gamma rays, electrons, and neutrinos produced at proton-proton interactions in the very high energy regime},
  author={Kelner, S. R. and Aharonian, F. A. and Bugayov, V. V.},
  journal={Physical Review D},
  volume={74},
  number={3},
  pages={034018},
  year={2006},
  doi={10.1103/PhysRevD.74.034018},
  archivePrefix={arXiv},
  eprint={astro-ph/0606058}
}

@article{kachelriess2019aafrag,
  title={AAfrag: Interpolation routines for Monte Carlo results on secondary production in proton-proton, proton-nucleus and nucleus-nucleus interactions},
  author={Kachelrie{\ss}, M. and Moskalenko, I. V. and Ostapchenko, S.},
  journal={Computer Physics Communications},
  volume={245},
  pages={106846},
  year={2019},
  doi={10.1016/j.cpc.2019.08.001},
  archivePrefix={arXiv},
  eprint={1904.05129}
}

@article{merten2017crpropa,
  title={CRPropa 3.1 -- A low energy extension based on stochastic differential equations},
  author={Merten, Lukas and Becker Tjus, Julia and Fichtner, Horst and Eichmann, Bj{\"o}rn and Sigl, G{\"u}nter},
  journal={Journal of Cosmology and Astroparticle Physics},
  volume={2017},
  number={06},
  pages={046},
  year={2017},
  doi={10.1088/1475-7516/2017/06/046},
  archivePrefix={arXiv},
  eprint={1704.07484}
}

@article{reichherzer2022regimes,
  title={Regimes of cosmic-ray diffusion in Galactic turbulence},
  author={Reichherzer, P. and Merten, L. and D{\"o}rner, J. and Becker Tjus, J. and Pueschel, M. J. and Zweibel, E. G.},
  journal={SN Applied Sciences},
  volume={4},
  pages={15},
  year={2022},
  doi={10.1007/s42452-021-04891-z},
  archivePrefix={arXiv},
  eprint={2104.13093}
}

@article{condorelli2023clusters,
  title={Impact of Galaxy Clusters on UHECR propagation},
  author={Condorelli, Antonio and Biteau, Jonathan and Adam, R{\'e}mi},
  journal={arXiv preprint arXiv:2309.04380},
  year={2023},
  archivePrefix={arXiv},
  eprint={2309.04380}
}

@article{adam2021coma,
  author={Adam, R. and Goksu, H. and Brown, S. and Rudnick, L. and Ferrari, C.},
  title={{$\gamma$-ray detection toward the Coma cluster with Fermi-LAT: Implications for the cosmic ray content in the hadronic scenario}},
  journal={Astronomy \& Astrophysics},
  volume={648},
  pages={A60},
  year={2021},
  doi={10.1051/0004-6361/202039660}
}

@article{baghmanyan2022coma,
  author={Baghmanyan, V. and others},
  title={Detailed study of extended {$\gamma$}-ray morphology in the vicinity of the Coma cluster with Fermi Large Area Telescope},
  journal={Monthly Notices of the Royal Astronomical Society},
  volume={516},
  pages={562--571},
  year={2022},
  doi={10.1093/mnras/stac2214}
}

@article{pinzke2010simulating,
  author={Pinzke, Anders and Pfrommer, Christoph},
  title={Simulating the gamma-ray emission from galaxy clusters: a universal cosmic ray spectrum and spatial distribution},
  journal={Monthly Notices of the Royal Astronomical Society},
  volume={409},
  pages={449--480},
  year={2010},
  doi={10.1111/j.1365-2966.2010.17328.x},
  archivePrefix={arXiv},
  eprint={1001.5023},
  primaryClass={astro-ph.CO}
}

@article{Aartsen2014,
  author  = {Aartsen, M. G. and others},
  collaboration = {IceCube Collaboration},
  title   = {Searches for Extended and Point-like Neutrino Sources with Four Years of {IceCube} Data},
  journal   = {\apj},
  year  = {2014},
  volume  = {796},
  number  = {2},
  eid   = {109},
  pages   = {109},
  doi   = {10.1088/0004-637X/796/2/109},
  archivePrefix = {arXiv},
  eprint  = {1406.6757},
  primaryClass  = {astro-ph.HE}
}

@article{reiprich2002mass,
  author = {Reiprich, Thomas H. and B{\"o}hringer, Hans},
  title = {The Mass Function of an X-Ray Flux-limited Sample of Galaxy Clusters},
  journal = {The Astrophysical Journal},
  volume = {567},
  number = {2},
  pages = {716--740},
  year = {2002},
  doi = {10.1086/338753},
  archivePrefix = {arXiv},
  eprint = {astro-ph/0111285}
}

@article{koldobskiy2021secondaries,
  title={Energy spectra of secondaries in proton-proton interactions},
  author={Koldobskiy, S. and Kachelrie{\ss}, M. and Lskavyan, A. and Neronov, A. and Ostapchenko, S. and Semikoz, D. V.},
  journal={Physical Review D},
  volume={104},
  number={12},
  pages={123027},
  year={2021},
  doi={10.1103/PhysRevD.104.123027},
  archivePrefix={arXiv},
  eprint={2110.00496}
}

@article{murase2013galaxy,
  title={Galaxy clusters as reservoirs of heavy dark matter and high-energy cosmic rays: constraints from neutrino observations},
  author={Murase, Kohta and Beacom, John F},
  journal={Journal of Cosmology and Astroparticle Physics},
  volume={2013},
  number={02},
  pages={028--028},
  year={2013}
}

@article{icecube2013evidence,
  title={Evidence for high-energy extraterrestrial neutrinos at the IceCube detector},
  author={Kopper, Claudio and Whitehorn, Nathan and Kurahashi Neilson, Naoko and IceCube Collaboration and others},
  booktitle={International Cosmic Ray Conference},
  volume={33},
  pages={1268},
  year={2013}
}

@article{dorner2025uncertainties,
  author        = {{Dörner}, Julien and
                   {Morejon}, Leonel and
                   {Kampert}, Karl-Heinz and
                   {Becker Tjus}, Julia},
  title         = {Uncertainties in Astrophysical Gamma-Ray and Neutrino
                   Fluxes from Proton-Proton Cross-Sections in the
                   {GeV} to {PeV} Range},
  journal       = {Journal of Cosmology and Astroparticle Physics},
  year          = {2025},
  month         = {apr},
  volume        = {2025},
  number        = {04},
  eid           = {043},
  pages         = {043},
  doi           = {10.1088/1475-7516/2025/04/043},
  eprint        = {2501.16967},
  archivePrefix = {arXiv},
  primaryClass  = {astro-ph.HE},
  adsurl        = {https://ui.adsabs.harvard.edu/abs/2025JCAP...04..043D}
}

@article{nishiwaki2021,
  author        = {Nishiwaki, Kosuke and Asano, Katsuaki and Murase, Kohta},
  title         = {Particle Reacceleration by Turbulence and Radio Constraints on Multimessenger High-energy Emission from the {Coma} Cluster},
  journal       = {The Astrophysical Journal},
  year          = {2021},
  volume        = {922},
  number        = {2},
  pages         = {190},
  doi           = {10.3847/1538-4357/ac1cdb},
  eprint        = {2105.04541},
  archivePrefix = {arXiv},
  primaryClass  = {astro-ph.HE}
}

@article{xi2018coma,
  author  = {Xi, Shao-Qiang and Wang, Xiang-Yu and Liang, Yun-Feng
             and Peng, Fang-Kun and Yang, Rui-Zi and Liu, Ruo-Yu},
  title   = {Detection of gamma-ray emission from the Coma cluster with
             Fermi Large Area Telescope and tentative evidence for an
             extended spatial structure},
  journal = {Physical Review D},
  volume  = {98},
  pages   = {063006},
  year    = {2018},
  doi     = {10.1103/PhysRevD.98.063006},
  archivePrefix = {arXiv},
  eprint  = {1709.08319}
}

@ARTICLE{healpix2005,
       author = {{G{\'o}rski}, K.~M. and {Hivon}, E. and {Banday}, A.~J. and {Wandelt}, B.~D. and {Hansen}, F.~K. and {Reinecke}, M. and {Bartelmann}, M.},
        title = "{HEALPix: A Framework for High-Resolution Discretization and Fast Analysis of Data Distributed on the Sphere}",
      journal = {\apj},
         year = 2005,
        month = apr,
       volume = {622},
       number = {2},
        pages = {759-771},
          doi = {10.1086/427976},
archivePrefix = {arXiv},
       eprint = {astro-ph/0409513},
 primaryClass = {astro-ph},
       adsurl = {https://scixplorer.org/abs/2005ApJ...622..759G}
}
\bibliographystyle{aasjournal}

\end{document}